\documentclass[11pt,letterpaper]{article}
\usepackage[T1]{fontenc}
\usepackage{lmodern}
\usepackage[hmargin=1.125in,vmargin=1in,footskip=30pt]{geometry}
\usepackage{amsmath,amssymb,amsthm}
\usepackage{microtype,booktabs}
\usepackage[numbers,square,comma]{natbib}
\usepackage{xcolor}
\usepackage{hyperref}

\definecolor{citegreen}{HTML}{409C68}
\hypersetup{colorlinks=true,linkcolor=black,citecolor=citegreen,urlcolor=black,
  pdfauthor={},pdftitle={Chasing Nested Convex Bodies Optimally}}
\newcommand{\bibdoi}[1]{\mbox{DOI:~\href{https://doi.org/#1}{\nolinkurl{#1}}}}

\title{Chasing Nested Convex Bodies Optimally}
\date{}
\newif\ifanonymous
\anonymousfalse
\newcommand{\AuthorBlock}[3]{%
  \makebox[.32\textwidth]{\large #1\thanks{#2. \texttt{#3}}}}
\ifanonymous
  \author{\large Anonymous Authors}
\else
  \author{%
    \AuthorBlock{Zhengbin Chen}
      {Shanghai University of Finance and Economics}
      {zbchen2005@gmail.com}\hfill
    \AuthorBlock{Yunsen Liang}
      {Gaoling School of Artificial Intelligence, Renmin University of China}
      {miraclysyunsenl@gmail.com}\hfill
    \AuthorBlock{Xinyu Wang}
      {Shenzhen International Graduate School, Tsinghua University}
      {xy-w26@mails.tsinghua.edu.cn}}
  \hypersetup{pdfauthor={Zhengbin Chen, Yunsen Liang, Xinyu Wang}}
\fi
\makeatletter
\renewcommand{\@maketitle}{%
  \vspace*{.6em}
  \begin{center}
    {\huge\bfseries\@title\par}
    \vspace{1.6em}
    \@author\par
  \end{center}
  \vspace{.4em}}
\makeatother

\newtheorem{theorem}{Theorem}[section]
\newtheorem{lemma}[theorem]{Lemma}
\newcounter{algorithm}
\theoremstyle{definition}
\newtheorem{definition}[theorem]{Definition}

\newcommand{\R}{\mathbb{R}}
\newcommand{\E}{\mathbb{E}}
\newcommand{\B}{\mathcal{B}}
\newcommand{\ip}[2]{\langle #1,#2\rangle}
\newcommand{\norm}[1]{\lVert #1\rVert}
\newcommand{\abs}[1]{\lvert #1\rvert}
\newcommand{\OPT}{\mathrm{OPT}}
\newcommand{\Id}{\mathrm{Id}}
\newcommand{\dd}{\mathrm{d}}
\newcommand{\dif}{\mathop{}\!\dd}
\newcommand{\ALG}{\mathrm{ALG}}
\newcommand{\fro}[1]{\norm{#1}_{\mathrm F}}
\begin{document}
\maketitle
\thispagestyle{plain}

\begin{abstract}\noindent
We study nested convex body chasing and determine the optimal
competitive ratio in \(d\)-dimensional \(\ell_p\) space for every
\(1\le p\le\infty\). For \(1\le p\le2\), our
\(O(\sqrt d)\)-competitive algorithm improves the bounds of
Bubeck et al.~\cite{BKL}, namely \(O_p(\sqrt{d\log(2d)})\) for fixed
\(1<p\le2\) and \(O(\sqrt d\,\log(2d))\) for \(p=1\), and matches
the \(\Omega(\sqrt d)\) lower bound~\cite{FL,BKL}. For \(p\ge2\),
the Euclidean algorithm and norm comparison give an \(O(d^{1-1/p})\)
competitive ratio, matching the \(\Omega(d^{1-1/p})\) lower
bound~\cite{FL,BKL}.
\end{abstract}

\section{Introduction}\label{sec:intro}

Friedman and Linial~\cite{FL} introduced \emph{convex body chasing}.
An online algorithm starts at a point \(x_0\) in a \(d\)-dimensional
normed space. On round \(t\) it receives a convex set \(K_t\) and
moves to a point \(x_t\in K_t\). How much farther must it travel than
a shortest path from \(x_0\) visiting the sets in order? 
They gave a constant-competitive algorithm in the plane.
Bubeck et al.~\cite{BLL} proved a \(2^{O(d)}\) bound in all dimensions.
Argue et al.~\cite{AGG} obtained \(O(d)\) in Euclidean space, and
Sellke~\cite{Sel} achieved a ratio of \(d\) in every norm. Recently,
Christianson~\cite[Theorem~1]{Chr} proved a matching \(\Omega(d)\)
lower bound in every norm.

Bansal et al.~\cite{BBE} initiated the study of \emph{nested convex
body chasing}, in which the requests satisfy
\(K_1\supseteq K_2\supseteq\cdots\supseteq K_T\).
In this setting, an optimal offline algorithm simply moves from its
initial position to a nearest point of \(K_T\).
Intersecting the convex constraints revealed up to each round
produces just such a nested sequence. Sinha and
Vaze~\cite[Appendix~A.8]{SV} use this observation to bound
cumulative violation in online constraint satisfaction.
Sarkar and Chakrabartty~\cite[Theorem~5.9]{SC} use a nested chaser
to control both regret and constraint violation in constrained
online convex optimization.

Bansal et al.~\cite{BBE} gave the first algorithm with a competitive
ratio depending only on the dimension, achieving a bound of
\(2^{O(d\log d)}\). Argue et al.~\cite{ABC} subsequently improved
this bound to \(O(d\log d)\) for arbitrary norms. Bubeck, Klartag, Lee, Li, and Sellke~\cite{BKL}
showed that following the Steiner point of each request has
worst-case movement \(\Theta(d)\) on nested sequences starting
with the Euclidean unit ball. The offline cost from the origin
is at most one. By combining weighted centroids with a Euclidean
chaser, they obtained nearly optimal competitive ratios for all
\(\ell_p\) norms~\cite{BKL}. Their upper bounds of
\(O(\sqrt{d\log d})\) in Euclidean space and \(O(\sqrt d\log d)\)
in \(\ell_1^d\) left gaps of \(O(\sqrt{\log d})\) and \(O(\log d)\),
respectively, relative to the \(\Omega(\sqrt d)\) lower
bounds~\cite{FL,BKL}.

\subsection{Our results}
We close both gaps and determine the optimal ratio for all \(p\), with \(1/\infty=0\). Table~\ref{tab:results} summarizes the previous best-known bounds and our results. The exact ratio \(d\) for \(p=\infty\) was already known.

\begin{theorem}\label{thm:main}
The optimal competitive ratio for nested convex body chasing in \(\ell_p^d\) is
\[
 \Theta\!\left(\max\big\{\sqrt d,d^{1-1/p}\big\}\right).
\]
For every \(1\le p\le\infty\), a deterministic online algorithm attains
the upper bound on all nested sequences of nonempty closed convex sets
without knowing their length in advance.
\end{theorem}

\begin{center}
\small
\refstepcounter{table}\label{tab:results}
\textbf{Table \thetable.} Competitive ratios for nested convex body chasing in \(\ell_p^d\).\\[5pt]
\renewcommand{\arraystretch}{1.5}
\setlength{\tabcolsep}{2.9pt}
\begin{tabular*}{\linewidth}{@{\extracolsep{\fill}}lccc@{}}
\toprule
Norm & Lower bound~\cite{FL,BKL} & Previous upper bound~\cite{BKL,Sel} & \textbf{This work}\\
\midrule
Euclidean & \(\Omega(\sqrt d)\) & \(O(\sqrt{d\log(2d)})\) & \(O(\sqrt d)\)\\
\(\ell_1\) & \(\Omega(\sqrt d)\) & \(O(\sqrt d\,\log(2d))\) & \(O(\sqrt d)\)\\[2pt]
\(1<p<2\) & \(\Omega(\sqrt d)\) & \(O\!\left(\sqrt{d\log(2d)\min\{\frac{1}{p-1},\log(2d)\}}\right)\) & \(O(\sqrt d)\)\\[2pt]
\(2<p<\infty\) & \(\Omega(d^{1-1/p})\) & \(O\!\left(\min\{d,d^{1-1/p}\sqrt{\log(2d)}\}\right)\) & \(O(d^{1-1/p})\)\\
\(\ell_\infty\) & \(d\) & \(d\) & \(O(d)\)\\
\bottomrule
\end{tabular*}
\end{center}
\subsection{Related Work}
\paragraph{General convex body chasing.}
Convex body chasing is a metrical task system~\cite{BLS} with zero
service cost on the request and infinite cost elsewhere. Special
cases include affine subspaces~\cite{ABN} and lines~\cite{BBC}.
Argue et al.~\cite{AGG} track the Steiner points of nested
sublevel sets of the work function. Sellke~\cite{Sel} applies the
functional Steiner point directly to the work function.
Christianson's matching lower bound~\cite{Chr} builds on a
construction of Bubeck, Coester, and Rabani~\cite{BCR} for
metrical service systems.

\paragraph{Nested convex body chasing.}
A selector assigns each convex body \(K\) a point in \(K\).
In Euclidean space, the Steiner point minimizes the Lipschitz
constant among selectors for the Hausdorff metric~\cite{PY}.
For nested sequences, Bubeck et al.~\cite[Theorem~4.1]{BKL}
showed that it minimizes the worst-case ratio of movement after
the first selection to the Hausdorff distance between the first
and last requests. Lipschitz continuity alone does not guarantee
competitiveness~\cite{AGM}.
Successive Euclidean projections trace a self-contracted
path~\cite{ABC}. Using the length bound of Manselli and
Pucci~\cite{MP}, Argue et al.~\cite[Theorem~1.3]{ABC} obtained
a competitive ratio of \(O(d^{(d+1)/2})\) for this rule
(see also~\cite{DDCL} for general self-contracted curves). Bansal et al.~\cite{BBE}
recurse on hyperplane sections. Argue et al.~\cite{ABC} separate
directions of small width before computing a centroid.
Bubeck et al.~\cite{BKL} combine a weighted centroid with a
Euclidean chaser in directions of small variance. Mart\'inez-Rubio and Guzm\'an~\cite[Eq.~(14) and Theorem~9]{MG}
allow different norms for bounding the requests and measuring
movement. They average minimizers of a regularized objective
under Gaussian perturbations, combining the two smoothing
operations studied by Abernethy et al.~\cite{ALST}.

\section{Preliminaries}\label{sec:prelim}

We work in \(\R^d\) with movement norm \(\norm{\cdot}\), unit ball
\(B\), and dual norm \(\norm{\cdot}_*\). Thus
\(\norm z=\sup_{\norm u_*\le1}\ip uz\). In \(\ell_p^d\) we write
\(B_p^d\) for the unit ball and \(\ell_q^d\) for the dual space,
where \(1/p+1/q=1\). We write \(\abs x=\norm x_2\) for Euclidean
length. The constants in \(\lesssim\) and \(\gtrsim\) are universal.
For a nonempty closed convex set \(K\subseteq\R^d\), the Euclidean
projection of \(x\) onto \(K\) is
\[
  \Pi_K(x)=\underset{z\in K}{\arg\min}\,\norm{x-z}_2^2.
\]

\begin{definition}[Nested convex body chasing]\label{def:chasing}
\normalfont
Starting at \(x_0\in\R^d\), an online algorithm receives nonempty
closed convex sets \(K_1\supseteq K_2\supseteq\cdots\). On round
\(t\) it chooses \(x_t\in K_t\) using only the requests through
round \(t\). For a prefix of length \(T\), the online and offline
costs are
\[
 \ALG(T)=\sum_{t=1}^T\norm{x_t-x_{t-1}},\qquad
 \OPT(T)=\min_{\substack{y_0=x_0\\y_t\in K_t,\ 1\le t\le T}}
              \sum_{t=1}^T\norm{y_t-y_{t-1}} .
\]
The algorithm is \emph{\(b\)-competitive} if
\(\ALG(T)\le b\OPT(T)\) for every request sequence and every
finite prefix \(T\), with no additive term. Its competitive ratio
is the infimum of such \(b\).
\end{definition}

We write \(\ALG_p\) and \(\OPT_p\) for costs in \(\ell_p^d\).
By translation we may take \(x_0=0\). Nesting then gives
\[
 \OPT(T)=\min_{x\in K_T}\norm x .
\]
Indeed, every feasible path ends in \(K_T\), so the triangle
inequality gives the lower bound. A minimizer exists because
\(K_T\) is closed and bounded sublevel sets of the norm are compact.
It belongs to every earlier request, so moving to it on the first
round and staying there attains the bound.

The following reduction applies to any norm~\cite[Claim~1.4]{ABC}.
At each scale \(R\), the algorithm sees only nonempty intersections
\(K_t\cap RB\), so the original requests may be unbounded.

\begin{lemma}[Doubling reduction, {\cite[Lemma~6 in the arXiv version]{BBE}}]\label{lem:doubling}
Suppose that for some \(r_0>0\) an online algorithm starting at
zero travels at most \(D\) on every nested sequence contained in
\(r_0B\), including its first move. Then there is a
\(4(1+D/r_0)\)-competitive algorithm for arbitrary nested requests
in the same norm.
\end{lemma}

\begin{definition}[Strong convexity]\label{def:curvature}
\normalfont
A function \(f:K\to\R\) on a convex set \(K\) is
\emph{\(\mu\)-strongly convex} with respect to \(\norm{\cdot}\) if,
for all \(x,y\in K\) and \(t\in[0,1]\),
\[
 f((1-t)x+ty)\le (1-t)f(x)+tf(y)
                  -\tfrac\mu2 t(1-t)\norm{x-y}^2 .
\]
For \(\mu=1\), this is uniform convexity of power two
as defined by Srebro et al.~\cite[Definition~1]{SST}. See also Boyd and
Vandenberghe~\cite[Section~9.1.2]{BV} for the Euclidean case
and Bubeck~\cite[Chapter~4]{Bub} for general norms.
\end{definition}

The next lemma gives two bounds on the gradient of a Laplace
average. We use the first at the last level of the algorithm
and the dimension-free bound at all earlier levels.

\begin{lemma}[Laplace smoothing]\label{lem:laplace}
Let \(Z\in\R^d\) have independent coordinates with density
\(e^{-\abs s}/2\). Let \(g:\R^d\to[0,\infty)\) be continuously
differentiable with \(m=\E g(Z)<\infty\) and
\(\sigma=(\E\abs{\nabla g(Z)}^2)^{1/2}<\infty\). Then
\begin{equation}\label{eq:laplace}
 \abs{\E\nabla g(Z)}
 \le \min\bigl\{\sqrt d\,m,\sqrt{2m\sigma}\bigr\}.
\end{equation}
\end{lemma}

\begin{proof}
Write \(S_j=\operatorname{sgn}(Z_j)\) and let \(Z_{-j}\) denote
all coordinates except \(Z_j\). Conditionally on \(Z_{-j}\), we apply the
Stein identity~\cite[Eq.~(3.7)]{MRRS} to the Laplace density to obtain
\[
 \E[S_j g(Z)\mid Z_{-j}]=\E[\partial_j g(Z)\mid Z_{-j}].
\]
Indeed, fix the other coordinates and write \(f(s)\) for \(g\)
as a function of its \(j\)-th coordinate. By Fubini's theorem,
\(f(s)e^{-\abs s}\) and its derivative are integrable for almost
every such choice. Hence this product tends to zero at both ends
of the line. Integrating its derivative on the two half-lines
gives the identity.
Consequently \(\E\nabla g(Z)=\E[Sg(Z)]\), which gives the first
bound since \(g\ge0\) and \(\abs S=\sqrt d\) almost surely.

For the second bound, fix a unit vector \(v\) and put \(X=\ip vS\).
Cauchy--Schwarz with weight \(g(Z)\) gives
\[
 \ip v{\E\nabla g(Z)}^2
 =\bigl(\E[Xg(Z)]\bigr)^2\le m\,\E[X^2g(Z)].
\]
To bound this second moment, separate the diagonal terms in
\(X^2=1+\sum_j v_j S_j(X-v_j S_j)\). Each \(X-v_j S_j\) depends
only on \(Z_{-j}\), so we may apply the conditional identity again.
It follows that
\[
\begin{aligned}
 \E[X^2g(Z)]
 &=m+\sum_j v_j\E[(X-v_j S_j)\partial_j g(Z)]\\
 &\le m+\left(\sum_j v_j^2\E[(X-v_j S_j)^2]\right)^{1/2}
             \sigma
 \le m+\sigma .
\end{aligned}
\]
Here we used Cauchy--Schwarz and
\(\E[(X-v_j S_j)^2]=1-v_j^2\) since the signs are independent.
Taking the supremum over \(v\) gives
\(\abs{\E\nabla g(Z)}^2\le m(m+\sigma)\).
If \(m\le\sigma\), this is at most \(2m\sigma\).
If \(m>\sigma\), Jensen's inequality gives
\(\abs{\E\nabla g(Z)}^2\le\sigma^2\le m\sigma\).
\end{proof}

\section{The Euclidean Algorithm}\label{sec:alg}

We first present our algorithm for Euclidean movement.
By Lemma~\ref{lem:doubling} with \(r_0=\sqrt d\), it suffices
to achieve \(O(d)\) total movement on nested requests
\[
 \sqrt d\,B_2^d\supseteq K_1\supseteq K_2
 \supseteq\cdots\supseteq K_T
\]
starting from \(x_0=0\).

At each level before the last, the algorithm takes the midpoint of an input point
and a stored center, then adds a perturbation. At the last level
it projects a perturbed point onto the current request. It plays
the average of these projections. The only state carried from one
round to the next is the collection of stored centers for each
realization of the perturbations.

\subsection{The Midpoint Update}\label{sec:midpoint}

Let
\[
 J=\lceil6\log_2 d\rceil,\qquad
 a_i=2^i,\qquad \lambda_i=2^{i/12},\qquad
 \sigma_i=\lambda_i/a_i \qquad (0\le i\le J).
\]
Let \(Z^{(0)},\ldots,Z^{(J)}\) be independent vectors with
independent standard Laplace coordinates. Fix a realization of
these vectors. On each round start at \(w_0=0\). After choosing
the stored center \(c_i\) at level \(i<J\), pass the point
\begin{equation}\label{eq:midpoint}
 w_{i+1}=\frac{w_i+c_i+\sigma_i Z^{(i)}}{2}
\end{equation}
to the next level. After the last update, play
\begin{equation}\label{eq:euclidean-output}
 x_t=\E_{Z^{(0)},\ldots,Z^{(J)}}
       \bigl[\Pi_{K_t}(w_J+\sigma_J Z^{(J)})\bigr].
\end{equation}
The expectation includes the dependence of \(w_J\) on the earlier
perturbations. When \(J=0\) the algorithm goes directly to the
projection.

To see why the midpoint arises, combine two quadratic penalties
of equal strength, one centered at \(w_i\) and one at \(c_i\).
Completing the square gives
\[
 \frac{a_i}{2}\abs{z-w_i}^2+\frac{a_i}{2}\abs{z-c_i}^2
 -\lambda_i\ip{Z^{(i)}}z
 =\frac{a_{i+1}}2\abs{z-w_{i+1}}^2+\mathrm{const}.
\]
The constant is independent of \(z\). The new penalty has twice the strength and is centered at
the perturbed midpoint. Its perturbation has scale \(\sigma_i/2\).

\subsection{Choosing the Centers}\label{sec:centers}

Suppose the input is \(w\) and we use a center \(u\) for the
current request \(K\). This determines the distribution of the
next input. We choose \(u\) so that the expected center at the
next level is again \(u\).

\begin{definition}[Candidate centers]\label{def:center}
\normalfont
Fix a nonempty compact convex set \(K\). The vectors
\(W^{(0)},\ldots,W^{(J)}\) are independent copies of the vector
in Lemma~\ref{lem:laplace}, independent of the \(Z^{(j)}\)'s.
Define the maps \(C_i^K:\R^d\to K\) in decreasing order of \(i\).
At the last level set
\begin{equation}\label{eq:center-terminal}
 C_J^K(w)=\E_{W^{(J)}}\bigl[\Pi_K(w+\sigma_J W^{(J)})\bigr].
\end{equation}
For \(i=J-1,\ldots,0\), let \(C_i^K(w)\) be the solution \(u\) of
\begin{equation}\label{eq:center-fixed-point}
 u=\E_{W^{(i)}}\left[C_{i+1}^K
     \left(\frac{w+u+\sigma_i W^{(i)}}2\right)\right].
\end{equation}
\end{definition}

\begin{lemma}[Nonexpansiveness of the centers]\label{lem:center}
The maps in Definition~\ref{def:center} are well defined, take
values in \(K\), and satisfy
\begin{equation}\label{eq:center-lipschitz}
 \abs{C_i^K(w)-C_i^K(w')}\le\abs{w-w'} .
\end{equation}
For \(i<J\), the right-hand side of~\eqref{eq:center-fixed-point}
is a \(1/2\)-contraction in \(u\).
\end{lemma}

We prove Lemma~\ref{lem:center} together with the potential
inequality in Section~\ref{sec:value}.

\subsection{The Online Algorithm}\label{sec:online-algorithm}

When \(K_t\) arrives, we process the levels in increasing order.
At level \(i<J\), the candidate is \(y=C_i^{K_t}(w_i)\).
On the first round or after a restart at an earlier level, we set
\(c_i=y\). Otherwise we keep \(c_i\) if \(\abs{c_i-y}\le1/a_i\).
If the test fails, we replace \(c_i\) by \(y\) and reinitialize
every later level on the same request. We call this a \emph{restart}.

We use the same realization of the \(Z^{(j)}\)'s throughout the
request sequence, maintaining separate centers for each realization.
The expectations over the \(W^{(j)}\)'s in Definition~\ref{def:center}
are evaluated separately. In particular, \(c_i\) on each round
depends only on the requests so far and on \(Z^{(0)},\ldots,Z^{(i-1)}\).

\begin{center}
\small
\leavevmode\refstepcounter{algorithm}\label{alg:main}
\setlength{\tabcolsep}{.45em}
\renewcommand{\arraystretch}{1.22}
\begin{tabular*}{\linewidth}
{@{}r@{\hspace{1em}}l@{\extracolsep{\fill}}l@{}}
\toprule
\multicolumn{3}{@{}l}{
\textbf{Algorithm \thealgorithm.}
Euclidean nested convex body chasing}\\
\midrule
\multicolumn{3}{@{}l}{
\textbf{Initialize}
\(x_0\gets0\), \(J\gets\lceil6\log_2d\rceil\).}\\
\multicolumn{3}{@{}l}{
For \(i=0,\ldots,J\), set
\(a_i\gets2^i\), \(\lambda_i\gets2^{i/12}\), and \(\sigma_i\gets\lambda_i/a_i\).}\\
\multicolumn{3}{@{}l}{
Let \(Z^{(0)},\ldots,Z^{(J)}
\overset{\mathrm{iid}}{\sim}
\operatorname{Laplace}(0,1)^{\otimes d}\).}\\
\multicolumn{3}{@{}l}{
\textbf{Maintain} a center \(c_i\) at each level \(i<J\)
for each realization of the perturbations.}\\[4pt]
\multicolumn{3}{@{}l}{
\textbf{When} \(K_t\) \textbf{arrives}}\\[2pt]
1 & \(w_0\gets0\)\\
2 & \(\mathsf{restart}\gets(t=1)\)\\
3 & \textbf{for} \(i=0,\ldots,J-1\) \textbf{do}\\
4 & \quad \(y\gets C_i^{K_t}(w_i)\)
  & \textit{Compute the candidate center.}\\
5 & \quad \textbf{if} \(\mathsf{restart}\)
    \textbf{or} \(\abs{c_i-y}>1/a_i\)
    \textbf{then}\\
6 & \qquad \(c_i\gets y\)
  & \textit{Update the stored center.}\\
7 & \qquad \(\mathsf{restart}\gets\mathrm{true}\)
  & \textit{Restart all subsequent levels.}\\
8 & \quad \(w_{i+1}\gets
    (w_i+c_i+\sigma_i Z^{(i)})/2\)
  & \textit{Perturb the midpoint.}\\[4pt]
9 & \multicolumn{2}{l@{}}{
    \textbf{Play}
    \(\displaystyle
    x_t=\E_{Z^{(0)},\ldots,Z^{(J)}}\!
    \left[
    \Pi_{K_t}(w_J+\sigma_J Z^{(J)})
    \right].
    \)}\\[5pt]
\bottomrule
\end{tabular*}
\end{center}

The algorithm is online, since all its decisions depend only
on the requests received so far. For every realization of the
perturbations, the projection in line 9 belongs to \(K_t\).
Compactness and convexity therefore imply \(x_t\in K_t\).
All expectations are evaluated exactly, so the algorithm
is deterministic.

Fix a realization of the perturbations and partition the requests
at each level \(i<J\) into consecutive \emph{blocks}. A block
begins whenever line 6 assigns \(c_i\), including when an earlier
level forces a restart. If a block at level \(i\) begins
at round \(v\) with input \(w\), its stored center is
\[
 c=C_i^{K_v}(w).
\]
Throughout the block, both the input \(w\) and the stored
center \(c\) remain fixed. Consequently, for each fixed
realization of \(Z^{(i)}\), the next level receives the same input
\[
 \frac{w+c+\sigma_i Z^{(i)}}2
\]
on every round of the block.

The threshold in line 5 compares two costs. Keeping a center \(c\)
when the candidate is \(y\) adds at most \(a_i\abs{c-y}^2/2\) to
the expected potential drop at the next level. On a restart, the distance
between consecutive starting centers is \(\abs{c-y}\). Section~\ref{sec:adjacent}
shows how these costs bound the movement.

\section{Analysis of the Algorithm}\label{sec:path}

\subsection{Potentials and the Movement Bound}\label{sec:basic}

We analyze the Euclidean algorithm and the variant for \(1\le p<2\)
together. Let \(N\) be a movement norm satisfying \(N(z)\le\abs z\).
The requests are nonempty compact convex subsets of
\(\B=\{z:N(z)\le\sqrt d\}\). Allow an integer initial level \(I\le0\),
extend \(a_i,\lambda_i,\sigma_i\) to \(I\le i\le J\) by the same
formulas, and let \(\phi\ge0\) be continuous and convex. Put
\[
 R_i(z)=\phi(z)+\frac{a_i}{2}\abs z^2,\qquad
 P_K(\theta)=\underset{z\in K}{\arg\max}\,\{\ip{\theta}z-R_J(z)\}.
\]
Algorithm~\ref{alg:main} has \(N=\abs{\cdot}\), \(I=0\), and
\(\phi=0\), so \(P_K(a_J w)=\Pi_K(w)\).

For the general algorithm, start at \(w_I=0\) and run the loop
from level \(I\), with independent perturbations at all levels.
Replace \(\Pi_K(w)\) by \(P_K(a_Jw)\) in~\eqref{eq:center-terminal}
and line 9. Keep the midpoint update and the fixed-point equation.
Use the test \(a_i\abs{c_i-y}^2>N(c_i-y)\) in line 5, which for
Euclidean movement is equivalent to \(\abs{c_i-y}>1/a_i\).

For the analysis we scale the input by setting \(\theta_i=a_iw_i\).
Since \(a_{i+1}=2a_i\), multiplying~\eqref{eq:midpoint} by
\(a_{i+1}\) gives
\begin{equation}\label{eq:general-output}
 \theta_{i+1}=\theta_i+a_i c_i+\lambda_i Z^{(i)},\qquad
 x_t=\E P_{K_t}(\theta_J+\lambda_J Z^{(J)}).
\end{equation}
Let \(Z\) have the law in Lemma~\ref{lem:laplace}. We define
the potentials for a single request \(K\) by
\begin{align}
 F_J^K(\theta)&=\E\max_{z\in K}
       \{\ip{\theta+\lambda_J Z}z-R_J(z)\},\label{eq:terminal-value}\\
 F_i^K(\theta)&=\max_{u\in\R^d}
 \left\{\E F_{i+1}^K(\theta+a_i u+\lambda_i Z)
                     -\frac{a_i}{2}\abs u^2\right\}\quad(i<J).
 \label{eq:potential}
\end{align}
The shift and its cost come from expanding the penalty
\(a_i\abs{z-u}^2/2\), using \(R_{i+1}(z)=R_i(z)+a_i\abs z^2/2\).
For \(K\supseteq L\), write
\(\Delta_i(K,L;\theta)=F_i^K(\theta)-F_i^L(\theta)\).

Fix a finite request sequence \(K_1\supseteq\cdots\supseteq K_T\).
Let \(w_{i,t}\) be the input to level \(i\) on round \(t\), write
\(\theta_{i,t}=a_iw_{i,t}\), and denote the stored center after
the update by \(c_{i,t}\). At level \(J\), put
\(c_{J,t}=C_J^{K_t}(w_{J,t})\). Define
\[
 p_{i,t}=\E c_{i,t},\qquad
 L_i=\sum_{t=2}^T N(p_{i,t}-p_{i,t-1}).
\]
Averaging over \(Z^{(J)}\) first in~\eqref{eq:general-output}
gives \(p_{J,t}=x_t\). Thus \(L_J\) is the movement after the
first round.

For each realization, let \(\mathcal P_i\) denote the partition
into level-\(i\) blocks for \(i<J\), with
\(\mathcal P_{I-1}=\{[1,T]\}\). We call the intervals in
\(\mathcal P_{i-1}\) the \emph{parent blocks} of level \(i\).
Their defining property is that the input \(\theta_{i,t}\) is
constant within each such interval. Let
\[
 D_i=\E\sum_{[s,e]\in\mathcal P_{i-1}}\Delta_i(K_s,K_e;\theta_{i,s})
\]
be the expected potential drop within these intervals. Set
\(L_{I-1}=0\) and \(D_{J+1}=0\).

\begin{lemma}[Movement in a ball]\label{lem:path}
For every nested sequence \(\sqrt d\,B_2^d\supseteq K_1\supseteq
\cdots\supseteq K_T\), Algorithm~\ref{alg:main} starting at \(x_0=0\)
satisfies
\[
 \sum_{t=1}^T\abs{x_t-x_{t-1}}\lesssim d.
\]
More generally, the same bound holds in \(N\) for the algorithm of
this section on requests in \(\B\) if
\(\phi\ge0\), \(\norm z_1\le d\), and \(R_I(z)\lesssim d\) on \(\B\), and if
each \(R_i\), \(I\le i<J\), is \(\mu_i\)-strongly convex in \(N\)
on \(\B\) with
\begin{equation}\label{eq:modulus}
 \mu_i\gtrsim\max\{a_i,a_i^{2/3}\}.
\end{equation}
\end{lemma}

We prove Lemma~\ref{lem:path} using three estimates. The first
relates changes in the centers to potential drops. The second
bounds the initial potential range. The third controls how
movement and potential drop change from one level to the next.
We prove them in Sections~\ref{sec:value}--\ref{sec:adjacent}.

\begin{lemma}[Centers and potential gaps]\label{lem:gradient}
Lemma~\ref{lem:center} holds for the general algorithm.
Each \(F_i^K\) is convex and differentiable, with
\begin{equation}\label{eq:gradient}
 \nabla F_i^K(\theta)=C_i^K(\theta/a_i).
\end{equation}
For \(i<J\), this center is the unique maximizer in~\eqref{eq:potential}.
Let \(K\supseteq L\) and suppose \(R_i\) is \(1\)-strongly convex
on \(K\) in a norm \(M\). For any \(\theta,\eta\), write
\(c=C_i^K(\theta/a_i)\) and \(y=C_i^L(\eta/a_i)\). Then
\begin{equation}\label{eq:gap}
 F_i^K(\theta)-F_i^L(\eta)-\ip{\theta-\eta}y
 \ge \tfrac12 M(c-y)^2 .
\end{equation}
In particular, if \(\theta=\eta\) then
\(\Delta_i(K,L;\theta)\ge\tfrac12 M(c-y)^2\).
\end{lemma}

\begin{lemma}[Range of the outer potential]\label{lem:range}
If \(\phi\ge0\), \(R_I(z)\lesssim d\), and \(\norm z_1\le d\) for every
\(z\in K\), then \(\abs{F_I^K(0)}\lesssim d\).
\end{lemma}

\begin{lemma}[Movement between consecutive levels]\label{lem:adjacent}
Under the hypotheses of Lemma~\ref{lem:path}, there is a constant
\(C>0\) such that, with \(\varepsilon_i=C\,2^{-\abs i/24}\)
for \(I\le i<J\) and \(\varepsilon_J=1\), we have
\begin{equation}\label{eq:forward}
 L_i\le L_{i-1}+2\varepsilon_iD_i,\qquad
 D_{i+1}\le(1+\varepsilon_i)D_i
 \qquad(I\le i\le J).
\end{equation}
\end{lemma}

\begin{proof}[Proof of Lemma~\ref{lem:path}]
We prove the general bound. In the Euclidean case,
\(\norm z_1\le\sqrt d\,\abs z\le d\) and \(R_0(z)\le d/2\)
on \(\B\). Moreover, \(\mu_i=a_i\) satisfies~\eqref{eq:modulus}
since \(i\ge0\).

By Lemma~\ref{lem:gradient}, the potential drops are nonnegative,
so \(D_i\ge0\). At the initial level there is only one parent block.
Lemma~\ref{lem:range} therefore gives
\[
 D_I=F_I^{K_1}(0)-F_I^{K_T}(0)\lesssim d .
\]
To apply Lemma~\ref{lem:adjacent}, combine the movement at one
level with the potential drop at the next. Define \(\mathcal E_i=L_{i-1}+D_i\) for \(I\le i\le J+1\).
Then \(\mathcal E_I=D_I\) and \(\mathcal E_{J+1}=L_J\).
Adding the inequalities in~\eqref{eq:forward} gives
\[
 \mathcal E_{i+1}\le L_{i-1}+(1+3\varepsilon_i)D_i
 \le(1+3\varepsilon_i)\mathcal E_i .
\]
Since \(\sum_{i=I}^J\varepsilon_i
 \le 1+C\sum_{i\in\mathbb Z}2^{-\abs i/24}=O(1)\), we obtain
\[
 L_J\le D_I\prod_{i=I}^J(1+3\varepsilon_i)
 \le D_I\exp\left(3\sum_{i=I}^J\varepsilon_i\right)\lesssim d.
\]
The first move costs at most \(\sqrt d\) since \(x_1\in\B\).
This proves the bound for every finite prefix.
\end{proof}

Applying Lemma~\ref{lem:doubling} with \(r_0=\sqrt d\) gives an
\(O(\sqrt d)\) competitive ratio in Euclidean space.

\subsection{The Potential Gap Inequality}\label{sec:value}

\begin{proof}[Proof of Lemmas~\ref{lem:center} and~\ref{lem:gradient}]
Even when two requests have the same input, their centers can
shift the next input by different amounts. This is why we prove
\eqref{eq:gap} for two inputs. We work backwards from \(J\).

First consider the consequences of~\eqref{eq:gap} for any two
maximizers \(c,y\) at a given level. With \(L=K\), take
\(M=\sqrt{a_i}\abs{\cdot}\) and add the inequalities in both orders to get
\[
 a_i\abs{c-y}^2\le\ip{\theta-\eta}{c-y}.
\]
Thus the maximizer is unique at each input and
\(\abs{c-y}\le\abs{\theta-\eta}/a_i\), which gives
\eqref{eq:center-lipschitz} in the original coordinates \(w=\theta/a_i\).
Moreover, if \(c_h\) denotes the maximizer at \(\theta+h\),
applying~\eqref{eq:gap} in both orders gives
\[
 0\le F_i^K(\theta+h)-F_i^K(\theta)-\ip hc
 \le\ip h{c_h-c}\le\frac{\abs h^2}{a_i}.
\]
The lower bound gives convexity and the upper bound identifies
the gradient as \(c\). This argument applies to any value function
satisfying the same inequality.

At level \(J\), write \(\Phi^K(w)=\max_{z\in K}\{\ip wz-R_J(z)\}\).
Compactness and strong convexity give a unique maximizer \(p=P_K(w)\).
For \(q=P_L(w')\in K\), strong convexity of \(R_J\) gives
\begin{equation}\label{eq:terminal-gap}
 \Phi^K(w)-\Phi^L(w')-\ip{w-w'}q
 =\ip w{p-q}-R_J(p)+R_J(q)\ge\tfrac12 M(p-q)^2.
\end{equation}
Indeed, compare \(p\) with \((1-t)p+tq\) in the maximization over
\(K\), apply strong convexity, divide by \(t>0\), and let
\(t\downarrow0\). The preceding argument shows that
\(P_K=\nabla\Phi^K\) is \(1/a_J\)-Lipschitz. Take
\(w=\theta+\lambda_J Z\) and \(w'=\eta+\lambda_J Z\) with the same
\(Z\). Then \(c=\E p=C_J^K(\theta/a_J)\) belongs to \(K\), and
\(y=\E q=C_J^L(\eta/a_J)\) belongs to \(L\). Taking expectations
in~\eqref{eq:terminal-gap} and using Jensen's inequality for
\(M^2\) proves~\eqref{eq:gap}. Thus the same gradient and Lipschitz
conclusions hold for the averaged value and center.

Suppose the conclusions hold at level \(i+1\). Write \(a=a_i\)
and \(\lambda=\lambda_i\). Since \(\nabla F_{i+1}^K\) takes values
in \(K\), the expectation in~\eqref{eq:potential} is Lipschitz in
\(u\). Subtracting \(a\abs u^2/2\) gives a continuous objective
tending to \(-\infty\) as \(\abs u\to\infty\). A maximizer exists.
The bounded gradient allows differentiation under the expectation.
At any maximizer \(c\), the first-order condition is
\[
 c=\E\nabla F_{i+1}^K(\theta+a c+\lambda Z)
   =\E C_{i+1}^K\left(\frac{\theta/a+c+\sigma_i Z}{2}\right).
\]
This is~\eqref{eq:center-fixed-point} at \(w=\theta/a\). Its
right-hand side belongs to \(K\) and contracts distances by a
factor of at most \(1/2\) by~\eqref{eq:center-lipschitz} at level
\(i+1\). Hence \(c=C_i^K(\theta/a)\).

Let \(y=C_i^L(\eta/a)\). Use the same perturbation for the two
inputs and put
\[
 \xi=\theta+a c+\lambda Z,\quad
 \xi'=\eta+a y+\lambda Z,\qquad
 c'=\nabla F_{i+1}^K(\xi),\quad y'=\nabla F_{i+1}^L(\xi').
\]
Then \(\E c'=c\) and \(\E y'=y\). Since
\(R_{i+1}(z)=R_i(z)+a\abs z^2/2\), adding the two strong convexity
inequalities shows that \(R_{i+1}\) is \(1\)-strongly convex in
the norm \(\widetilde M(z)=(M(z)^2+a\abs z^2)^{1/2}\).
Applying~\eqref{eq:gap} at the next level and then Jensen's
inequality yields
\[
\begin{aligned}
 \E\bigl[F_{i+1}^K(\xi)-F_{i+1}^L(\xi')-\ip{\xi-\xi'}{y'}\bigr]
 &\ge \tfrac12\E\widetilde M(c'-y')^2\\
 &\ge \tfrac12 M(c-y)^2+\tfrac a2\abs{c-y}^2 .
\end{aligned}
\]
Since \(\xi-\xi'=\theta-\eta+a(c-y)\) is deterministic,
\eqref{eq:potential} rewrites the left-hand side as
\[
\begin{aligned}
 &F_i^K(\theta)-F_i^L(\eta)
   +\tfrac a2(\abs c^2-\abs y^2)-\ip{\theta-\eta+a(c-y)}y\\
 &\qquad= F_i^K(\theta)-F_i^L(\eta)-\ip{\theta-\eta}y
           +\tfrac a2\abs{c-y}^2 .
\end{aligned}
\]
Canceling \(a\abs{c-y}^2/2\) proves~\eqref{eq:gap} and completes
the induction.
\end{proof}

\subsection{Range of the Outer Potential}\label{sec:range}

\begin{proof}[Proof of Lemma~\ref{lem:range}]
For any \(z\in K\), choosing \(z\) at the terminal level and
\(u=z\) at every earlier level gives
\(F_i^K(\theta)\ge\ip{\theta}z-R_i(z)\) by backward induction.
Here we used \(\E Z=0\) and \(R_{i+1}(z)=R_i(z)+a_i\abs z^2/2\).
In particular \(F_I^K(0)\ge-R_I(z)\).

For the upper bound we prove
\begin{equation}\label{eq:quadratic-bound}
 F_i^K(\theta)\le\frac{\abs\theta^2}{2a_i}+B_i .
\end{equation}
Since \(\phi\ge0\), dropping \(\phi\) and maximizing over
\(\R^d\) in~\eqref{eq:terminal-value} gives
\[
 F_J^K(\theta)\le\frac{\E\abs{\theta+\lambda_J Z}^2}{2a_J}
 =\frac{\abs\theta^2}{2a_J}+\frac{d\lambda_J^2}{a_J}.
\]
Thus \(B_J=d\lambda_J^2/a_J\) suffices.

At level \(i<J\), write \(a=a_i\) and \(\lambda=\lambda_i\).
The identity
\begin{equation}\label{eq:square}
 \frac{\abs{\theta+a u}^2}{4a}-\frac a2\abs u^2
 =\frac{\abs\theta^2}{2a}-\frac{\abs{\theta-a u}^2}{4a}
\end{equation}
explains why doubling the quadratic coefficient preserves the
form of~\eqref{eq:quadratic-bound}. Indeed, applying the induction
hypothesis at level \(i+1\) in~\eqref{eq:potential} gives
\[
 F_i^K(\theta)\le B_{i+1}+\max_u
 \left\{\frac{\E\abs{\theta+a u+\lambda Z}^2}{4a}
                 -\frac a2\abs u^2\right\}
 =B_{i+1}+\frac{\abs\theta^2}{2a}+\frac{d\lambda^2}{2a}.
\]
For \(i\ge0\), these increments sum to \(O(d)\) since
\(\lambda_i^2/a_i=2^{-5i/6}\). This proves the Euclidean case.

For \(i<0\), we reduce the noise term before using the quadratic
bound. Since \(\nabla F_{i+1}^K\) lies in \(K\), we have
\(\abs{F_{i+1}^K(v)-F_{i+1}^K(v')}\le d\norm{v-v'}_\infty\).
Set \(r=\log(1/a)\) and
\(\widetilde Z_j=\operatorname{sgn}(Z_j)(\abs{Z_j}-r)_+\), where
\(s_+=\max\{s,0\}\). Then \(\norm{Z-\widetilde Z}_\infty\le r\),
\(\E\widetilde Z=0\), and
\[
 \E\abs{\widetilde Z}^2=d\int_r^\infty (s-r)^2e^{-s}\dif s
 =2d e^{-r}.
\]
Replacing \(Z\) by \(\widetilde Z\) in~\eqref{eq:potential} costs
at most \(d\lambda r\) for every \(u\). The same calculation using
\eqref{eq:square} therefore allows
\[
 B_i=B_{i+1}+d\lambda r+\frac{d\lambda^2}{2a}e^{-r}
     =B_{i+1}+d\left(\abs i(\log 2)\,2^{i/12}+\tfrac12 2^{i/6}\right).
\]
These increments sum to \(O(d)\) over all negative levels.
Thus \(F_I^K(0)\le B_I=O(d)\).
\end{proof}

\subsection{Movement Between Consecutive Levels}\label{sec:adjacent}

\begin{proof}[Proof of Lemma~\ref{lem:adjacent}]
We first bound the movement within parent blocks and the potential
drop passed to the next level. We then use the fixed-point equation
to account for the changes at parent block boundaries.

\emph{Movement within parent blocks.}
We will show that
\begin{equation}\label{eq:within}
 \E\sum_{[s,e]\in\mathcal P_{i-1}}
       \sum_{t=s+1}^e N(c_{i,t}-c_{i,t-1})
 \le\varepsilon_iD_i .
\end{equation}
At level \(J\), fix two consecutive requests \(K\supseteq L\)
in the same parent block and let \(\theta\) be their common
scaled input. Recall from Section~\ref{sec:value} that
\(\Phi^K(w)=\max_{z\in K}\{\ip wz-R_J(z)\}\).
Apply Lemma~\ref{lem:laplace} to
\(g(w)=(\Phi^K-\Phi^L)(\theta+\lambda_J w)\).
Nesting gives \(g\ge0\). By the proof of Lemma~\ref{lem:gradient},
\(\nabla\Phi^K=P_K\) and \(\nabla\Phi^L=P_L\), so \(g\) has
a bounded continuous gradient. Its mean is \(\Delta_J(K,L;\theta)\).
The chain rule and the first bound in~\eqref{eq:laplace} give
\[
 N\bigl(C_J^K(\theta/a_J)-C_J^L(\theta/a_J)\bigr)
 \le \frac1{\lambda_J}\abs{\E\nabla g(Z)}
 \le \frac{\sqrt d}{\lambda_J}\Delta_J(K,L;\theta)
 \le \Delta_J(K,L;\theta),
\]
since \(N\le\abs{\cdot}\) and \(\lambda_J\ge\sqrt d\).
Summing over consecutive requests within each parent block
telescopes the potential drops. Averaging over the blocks'
inputs proves~\eqref{eq:within} for \(\varepsilon_J=1\).
The second inequality in~\eqref{eq:forward} holds at this level
since \(D_{J+1}=0\).

Now fix \(i<J\). Within a parent block, let \(K\) be the request
on which the current center was stored, \(L\subseteq K\) a later
request, and \(\theta\) the common scaled input. Write
\[
 a=a_i,\quad \lambda=\lambda_i,\quad
 c=C_i^K(\theta/a),\quad y=C_i^L(\theta/a),\quad
 \Delta=\Delta_i(K,L;\theta).
\]
If the algorithm keeps \(c\), it passes \(\xi=\theta+a c+\lambda Z\)
to the next level. To compute the excess drop caused by keeping
\(c\), let \(U=F_{i+1}^K-F_{i+1}^L\) and put
\[
 H_L(u)=\E F_{i+1}^L(\theta+a u+\lambda Z)-\tfrac a2\abs u^2 .
\]
By~\eqref{eq:potential}, \(\E U(\xi)-\Delta=H_L(y)-H_L(c)\).
This is nonnegative even if \(c\notin L\), since \(y\) maximizes
\(H_L\) over all of \(\R^d\). The function \(H_L(u)+a\abs u^2/2\)
is convex, with gradient \(a y\) at \(y\) since \(\nabla H_L(y)=0\).
Its supporting affine function at \(y\) gives
\[
 H_L(c)-H_L(y)\ge a\ip y{c-y}-\tfrac a2(\abs c^2-\abs y^2)
 =-\tfrac a2\abs{c-y}^2.
\]
Thus
\begin{equation}\label{eq:keep}
 0\le\E U(\xi)-\Delta\le\frac a2\abs{c-y}^2.
\end{equation}

By~\eqref{eq:gap} with \(M=\sqrt a\abs{\cdot}\),
\(a\abs{c-y}^2/2\le\Delta\). Thus the expected drop at the next
level is at most \(2\Delta\). Repeating this factor at every
level would be too costly. We use the second bound in
Lemma~\ref{lem:laplace} to improve the estimate for small drops.

At level \(i+1\) the quadratic penalty has strength \(2a\).
Applying~\eqref{eq:gap} with \(M=\sqrt{2a}\abs{\cdot}\) at equal
inputs gives
\[
 a\abs{\nabla U(w)}^2
 =a\abs{\nabla F_{i+1}^K(w)-\nabla F_{i+1}^L(w)}^2\le U(w).
\]
Take \(g(w)=U(\theta+a c+\lambda w)\). This nonnegative function
has bounded continuous gradient. The parameters of
Lemma~\ref{lem:laplace} satisfy
\[
 m=\E U(\xi)\le 2\Delta,\qquad
 \sigma^2=\lambda^2\E\abs{\nabla U(\xi)}^2\le \lambda^2 m/a.
\]
Consequently
\[
 \abs{\E\nabla U(\xi)}^2
 =\lambda^{-2}\abs{\E\nabla g(Z)}^2
 \le\frac{2m\sigma}{\lambda^2}
 \le\frac{2m^{3/2}}{\lambda\sqrt a}.
\]

To turn this estimate into a bound on \(\abs{c-y}\), let \(T_L\)
be the right-hand side of~\eqref{eq:center-fixed-point} for \(L\)
at \(w=\theta/a\). By~\eqref{eq:gradient} and the fixed-point
equation for \(K\),
\[
 c-T_L(c)=\E\bigl[\nabla F_{i+1}^K(\xi)-\nabla F_{i+1}^L(\xi)\bigr]
         =\E\nabla U(\xi).
\]
Since \(T_L(y)=y\) and \(T_L\) is a \(1/2\)-contraction,
\(\abs{c-y}\le\abs{\E\nabla U(\xi)}+\abs{c-y}/2\). Hence
\begin{equation}\label{eq:displacement}
 a\abs{c-y}^2\le 4a\abs{\E\nabla U(\xi)}^2
 \lesssim\frac{\sqrt a}{\lambda}\Delta^{3/2}.
\end{equation}

The restart test compares \(a\abs{c-y}^2\) with \(N(c-y)\).
To bound the latter, take \(M=\sqrt{\mu_i}\,N\) in~\eqref{eq:gap},
which gives \(N(c-y)\le\sqrt{2\Delta/\mu_i}\).
Taking the geometric mean with~\eqref{eq:displacement} turns the
powers \(3/2\) and \(1/2\) into a linear bound in \(\Delta\),
\begin{equation}\label{eq:transfer}
 \min\{a\abs{c-y}^2,N(c-y)\}
 \le\sqrt{a\abs{c-y}^2N(c-y)}
 \lesssim\left(\frac{a}{\mu_i\lambda^2}\right)^{1/4}\Delta
 \lesssim 2^{-\abs i/24}\Delta .
\end{equation}
For the last inequality, \(\lambda^2=a^{1/6}\) and~\eqref{eq:modulus}
give \(a/(\mu_i\lambda^2)\lesssim\min\{a^{-1/6},a^{1/6}\}
=2^{-\abs i/6}\). Choose \(C\) large enough that the smaller cost
is at most \(\varepsilon_i\Delta\) for every \(i<J\).

\emph{Summing over blocks.}
Fix \(Z^{(I)},\ldots,Z^{(i-1)}\).
This fixes the parent blocks and every decision at level \(i\)
before the midpoint perturbation. In particular, it fixes
\(\mathcal P_i\) independently of \(Z^{(i)}\).
Within a parent block \([s,e]\), abbreviate
\(\Delta(v,t)=\Delta_i(K_v,K_t;\theta_{i,s})\).
Let \(v_1=s<\cdots<v_k\) be the starting rounds of the
level-\(i\) blocks in \([s,e]\), and \(t_j\) the end of block \(j\).
Set \(v_{k+1}=e\) and \(d_j=\Delta(v_j,v_{j+1})\). By monotonicity,
\[
 \Delta(v_j,t_j)\le d_j,\qquad \sum_{j=1}^k d_j=\Delta(s,e).
\]

For \(j<k\), the restart at \(v_{j+1}\) is triggered by the distance
test, since the parent block has not ended. Thus the distance
term is the minimum in~\eqref{eq:transfer}, giving
\[
 N(c_{i,v_{j+1}}-c_{i,v_j})\le\varepsilon_i d_j .
\]
These are all the changes of the center inside \([s,e]\).
Throughout block \(j\), the next level receives the scaled input
\(\xi_j=\theta_{i,s}+a_i c_{i,v_j}+\lambda_i Z^{(i)}\).
If \(t_j>v_j\), the test kept the center at \(t_j\), so the
quadratic term is the minimum in~\eqref{eq:transfer}. By
\eqref{eq:keep} and~\eqref{eq:transfer},
\[
 \E_{Z^{(i)}}\Delta_{i+1}(K_{v_j},K_{t_j};\xi_j)
 \le (1+\varepsilon_i)\Delta(v_j,t_j)
 \le (1+\varepsilon_i)d_j.
\]
This holds for a singleton block as well, since its drop is zero.
Summing both estimates over \(j\), then over parent blocks, and
averaging over the earlier perturbations gives~\eqref{eq:within}
and \(D_{i+1}\le(1+\varepsilon_i)D_i\).

\emph{Movement at parent block boundaries.}
For \(i=I\) there are no such boundaries, and Jensen's inequality
in~\eqref{eq:within} gives \(L_I\le\varepsilon_I D_I\).
For \(i>I\), condition on \(Z^{(I)},\ldots,Z^{(i-2)}\).
This fixes the history at level \(i-1\) and its block partition.
Consider the difference
\[
 q_{i,t}=\E_{Z^{(i-1)}}c_{i,t}-c_{i-1,t}.
\]
At the start \(s\) of a parent block, write \(w=w_{i-1,s}\) and
\(c=c_{i-1,s}=C_{i-1}^{K_s}(w)\). The restart forces level \(i\)
to use its candidate, so
\[
 \E_{Z^{(i-1)}}c_{i,s}
 =\E_{Z^{(i-1)}} C_i^{K_s}
       \left(\frac{w+c+\sigma_{i-1}Z^{(i-1)}}{2}\right)=c
\]
by~\eqref{eq:center-fixed-point}. The same equality holds at
\(i=J\) by the definition of \(c_{J,s}\). Thus \(q_{i,s}=0\).

Within \([s,e]\) the parent center is constant. Hence
\[
 \sum_{t=s+1}^e N(q_{i,t}-q_{i,t-1})
 \le\E_{Z^{(i-1)}}\sum_{t=s+1}^e N(c_{i,t}-c_{i,t-1}).
\]
If \(e<T\), resetting \(q_{i,e+1}\) to zero costs \(N(q_{i,e})\),
at most the sum on the left since \(q_{i,s}=0\). Finally
\(p_{i,t}-p_{i-1,t}=\E q_{i,t}\). Summing over blocks and applying
Jensen's inequality and~\eqref{eq:within} gives
\[
 L_i\le L_{i-1}+\E\sum_{t=2}^T N(q_{i,t}-q_{i,t-1})
 \le L_{i-1}+2\varepsilon_i D_i .\qedhere
\]
\end{proof}

\section{Extension to \texorpdfstring{\(\ell_p\)}{ℓp} Spaces}\label{sec:smallp}

For \(2<p\le\infty\), run the Euclidean algorithm on the same
requests. Since \(\norm z_p\le\abs z\le d^{1/2-1/p}\norm z_p\),
applying the first inequality to the online path and the second
to an optimal offline path in \(\ell_p^d\) gives
\[
 \ALG_p(T)\le\ALG_2(T)\lesssim\sqrt d\,\OPT_2(T)
 \le d^{1-1/p}\OPT_p(T).
\]

It remains to consider \(1\le p<2\). Set
\[
 N(z)=d^{1/2-1/p}\norm z_p,\qquad
 \B=\{z:N(z)\le\sqrt d\}=d^{1/p}B_p^d.
\]
Rescaling the norm preserves the competitive ratio. Norm comparison gives
\(N(z)\le\abs z\) for every \(z\) and
\(\norm z_1\le\sqrt d\,N(z)\le d\) on \(\B\).

The Euclidean algorithm starts with the penalty \(\abs z^2/2\).
On the new ball,
\[
 \max_{z\in\B}\abs z^2=d^{2/p},
\]
since \(\abs z\le\norm z_p\) and equality holds on a coordinate
axis. For \(p<2\) this can be much larger than \(d\), so the
initial penalty no longer gives the range bound of
Lemma~\ref{lem:range}. For \(1<p<2\), the function
\(\norm z_p^2/(2(p-1))\) is \(1\)-strongly convex in
\(\ell_p\)~\cite[Lemma~17]{SS}. Its coefficient diverges as
\(p\) approaches one, so Bubeck et al.~\cite[Section~5]{BKL}
use a nearby exponent in that regime. We reduce the initial
quadratic coefficient and add a convex penalty that also works at \(p=1\).

For requests in \(\B\), use the algorithm of Section~\ref{sec:basic}
with \(I=-J\). Initialize \(w_{-J}=0\) on each round and
maintain the centers \(c_{-J},\ldots,c_{J-1}\) across rounds.
Use the additional penalty
\begin{equation}\label{eq:reg}
 \phi(z)=\sum_{j=1}^d\psi_p(z_j),\qquad
 \psi_p(t)=(1+t^2)^{p/2}-1 .
\end{equation}
In~\eqref{eq:center-terminal} and in line 9, use
\(P_K(a_J w)\) in place of \(\Pi_K(w)\), with
\(R_J(z)=\phi(z)+a_J\abs z^2/2\).
The midpoint update~\eqref{eq:midpoint} is unchanged.
In line 5 the distance test becomes
\[
 a_i\abs{c_i-y}^2>d^{1/2-1/p}\norm{c_i-y}_p .
\]
The flag still forces initialization on the first round and
after any restart at an earlier level.

The penalty \(\phi\) is convex since \(t\mapsto(1+t^2)^{1/2}\) is convex and
\(u\mapsto u^p\) is convex and increasing for \(u\ge0\).

\begin{lemma}\label{lem:scalar}
For \(1\le p<2\), the penalty in~\eqref{eq:reg} satisfies
\(0\le\phi(x)\le d\) on \(\B\), and \(R_i\) satisfies~\eqref{eq:modulus}.
\end{lemma}
\begin{proof}
Subadditivity of \(t^{p/2}\) on the positive half-line gives
\(0\le\psi_p(t)\le\abs t^p\), proving the range bound.
Write \(u=(1+t^2)^{1/2}\). By weighted AM--GM,
\(1+(p-1)t^2\ge(1+t^2)^{p-1}\). Consequently
\begin{equation}\label{eq:scalar}
 \psi_p''(t)=p u^{p-4}(1+(p-1)t^2)\ge u^{-3(2-p)},\qquad
 a+\psi_p''(t)\ge a^{2/3}u^{-(2-p)} .
\end{equation}
The second inequality uses \(a+b\ge a^{2/3}b^{1/3}\) for \(a,b\ge0\).

For positive weights \(u_j\), H\"older's inequality gives
\begin{equation}\label{eq:weighted}
 \norm z_p^2\le
 \left(\sum_j u_j^p\right)^{2/p-1}\sum_j u_j^{-(2-p)}z_j^2 .
\end{equation}
Indeed, factor \(\abs{z_j}^p\) as
\((u_j^{-(2-p)}z_j^2)^{p/2}(u_j^p)^{(2-p)/2}\), apply H\"older
with exponents \(2/p\) and \(2/(2-p)\), and raise to \(2/p\).
For \(u_j=(1+x_j^2)^{1/2}\) we have
\(\sum_j u_j^p=d+\phi(x)\le2d\). Thus
\[
 N(z)^2\le 2\sum_j u_j^{-(2-p)}z_j^2,\qquad
 \ip z{\nabla^2 R_i(x)z}\ge\tfrac12 a_i^{2/3}N(z)^2
\]
by~\eqref{eq:scalar}. The quadratic term alone contributes
\(a_i\abs z^2\ge a_iN(z)^2\). Integrating along segments proves
\eqref{eq:modulus}.
\end{proof}

Since \(a_{-J}=2^{-J}\le1/d\) and
\(\abs z\le\norm z_1\le d\) on \(\B\), Lemma~\ref{lem:scalar} gives
\(0\le R_{-J}(z)\le d+d/2\). All hypotheses of Lemma~\ref{lem:path} now hold.
The total movement in \(N\), including the first move, is \(O(d)\).
Lemma~\ref{lem:doubling} with radius \(\sqrt d\) now gives
an \(O(\sqrt d)\) competitive ratio in \(\ell_p^d\).

\begin{proof}[Proof of Theorem~\ref{thm:main}]
The upper bounds in Section~\ref{sec:basic} and this section
match the lower bound of Bubeck et al.~\cite[Lemma~5.4]{BKL}
for every \(1\le p\le\infty\) (see also~\cite[Theorem~1.2]{Pap}).
\end{proof}

\section*{AI Disclosure}
GPT-6.3 Astra assisted with the development and
exposition of many of the mathematical arguments in this work.
The authors carefully verified the proofs and revised the manuscript's
organization and presentation for clarity. The authors take full
responsibility for the final text and results.

\clearpage
\appendix
\section{Nested chasing in mixed norms}\label{sec:mixed}

Let \(1\le p,q\le\infty\) be independent exponents with conjugates
\(p'\) and \(q'\), respectively. For a matrix \(x\in\R^{m\times n}\)
with rows \(x_1,\ldots,x_m\), the norm in \(\ell_p^m(\ell_q^n)\) is
\[
 \norm{x}_{p,q}=\norm{(\norm{x_i}_q)_{i=1}^m}_p.
\]
We write \(\abs x=\fro x\) for the Frobenius norm and
\(\beta(s)=\max\{1/2,1-1/s\}\) for the exponent in
Theorem~\ref{thm:main}.

\begin{theorem}[Mixed norms]\label{thm:mixed}
For all \(m,n\ge1\) and \(1\le p,q\le\infty\), the optimal competitive
ratio for nested convex body chasing in \(\ell_p^m(\ell_q^n)\) is
\[
 \Theta\!\left(m^{\beta(p)}n^{\beta(q)}\right).
\]
A deterministic algorithm attains the upper bound. The lower bound
holds in expectation for randomized algorithms on fixed request sequences.
\end{theorem}

For the upper bound, we use the scalar penalties of
Section~\ref{sec:smallp} to assign a scale to each row and then
penalize the vector of scales. For the lower bound, we take a
Kronecker product of two matrices, one for each exponent.

\subsection{The row penalty and its curvature}\label{sec:row-penalty}

First suppose \(1\le p,q\le2\). Set
\[
 d=mn,\qquad W=m^{1/p-1/2}n^{1/q-1/2},\qquad
 N(z)=\norm z_{p,q}/W,\qquad
 \B=\{x:\norm x_{p,q}\le m^{1/p}n^{1/q}\}.
\]
Thus \(\B\) has radius \(\sqrt d\) in \(N\), and \(N(z)\le\abs z\)
by norm comparison within and across rows. We use
the algorithm of Section~\ref{sec:basic} with \(I=-J\), restarting
when \(a_i\abs{c_i-y}^2>N(c_i-y)\).
In the center problem and in line 9 we use the row penalty
\(\phi\) defined below in place of the scalar penalty~\eqref{eq:reg}. We first normalize the entries of
each row and then penalize the resulting row scales.

Recall \(\psi_b(t)=(1+t^2)^{b/2}-1\) for \(1\le b\le2\), and set
\(\alpha_b=3(2-b)\). Write \(U=(1+t^2)^{1/2}\). The proof of
Lemma~\ref{lem:scalar} gives
\[
 0\le\psi_b(t)\le\abs t^b,\qquad
 \psi_b''(t)\ge U^{-\alpha_b},\qquad
 \psi_b'(t)/t=bU^{b-2}\ge U^{-\alpha_b}\quad(t\ne0).
\]
These bounds include \(b=2\).

Set \(S(0)=0\). For a nonzero row \(v\in\R^n\), define \(S(v)>0\)
by
\begin{equation}\label{eq:row-scale}
 \sum_{j=1}^n\psi_q(v_j/S(v))=n .
\end{equation}
The left side decreases continuously and strictly from infinity
to zero as the scale increases. Thus \(S\) is the norm with unit
ball \(\{v:\sum_j\psi_q(v_j)\le n\}\), a bounded symmetric convex
set containing a neighborhood of zero. Put
\[
 s=S(v),\qquad y=v/s,\qquad U_j=(1+y_j^2)^{1/2},\qquad
 A=\sum_j\psi_q'(y_j)y_j .
\]
The defining equation gives
\begin{equation}\label{eq:row-shape}
 \sum_j U_j^q=2n,\qquad S(v)\le n^{-1/q}\norm v_q,\qquad
 n\le A\le4n .
\end{equation}
Indeed, \(n\le\sum_j\abs{y_j}^q\), while
\(\psi_q(y_j)\le y_j\psi_q'(y_j)\le qU_j^q\) by convexity and
the derivative formula. Since the derivative of the left side
of~\eqref{eq:row-scale} with respect to \(s\) is \(-A/s<0\),
the function \(S\) is twice continuously differentiable away
from zero.

Our penalty is
\begin{equation}\label{eq:mixed-penalty}
 \phi(x)=n\sum_{i=1}^m\psi_p(S(x_i)).
\end{equation}
It is convex because \(\psi_p\) is convex and nondecreasing on
\([0,\infty)\). For \(x\in\B\), put \(s_i=S(x_i)\) and
\(T_i=(1+s_i^2)^{1/2}\). By~\eqref{eq:row-shape},
\[
 \sum_i s_i^p\le n^{-p/q}\norm{x}_{p,q}^p\le m,\qquad
 \phi(x)\le d,\qquad \sum_i T_i^p=m+\phi(x)/n\le2m .
\]

\begin{lemma}\label{lem:mixed-curvature}
For \(a>0\), the function \(a\abs x^2/2+\phi(x)\) is strongly
convex in \(N\) on \(\B\) with modulus at least
\(\max\{a,a^{2/3}/8\}\).
\end{lemma}
\begin{proof}
Consider a nonzero row \(v\) and direction \(z\). Write
\(v+tz=s(t)y(t)\), where \(s(t)=S(v+tz)\). Dots denote derivatives
at \(t=0\). Then
\(s\dot y=z-\dot s\,y\) and
\(s\ddot y=-\ddot s\,y-2\dot s\,\dot y\).
Differentiating~\eqref{eq:row-scale} gives
\(\sum_j\psi_q'(y_j)\dot y_j=0\). This cancels the term involving
\(\dot s\,\dot y\) in the second derivative, yielding
\[
 \dot s=\frac{\sum_j\psi_q'(y_j)z_j}{A},\qquad
 s\ddot s=\frac1A\sum_j\psi_q''(y_j)(z_j-\dot s\,y_j)^2 .
\]
The second formula controls the change in row shape. The outer
function supplies the curvature in the radial direction. Put
\(T=(1+s^2)^{1/2}\) and \(w_j=U_j^{-\alpha_q}\). Using \(A\le4n\),
\begin{align*}
 \left.\frac{\mathrm d^2}{\mathrm dt^2}n\psi_p(s(t))\right|_{t=0}
 &=n\psi_p''(s)\dot s^2+n\frac{\psi_p'(s)}s\,s\ddot s\\
 &\ge T^{-\alpha_p}
   \left(n\dot s^2+\tfrac14\sum_jw_j(z_j-\dot s\,y_j)^2\right)\\
 &\ge \tfrac18 T^{-\alpha_p}\sum_jw_jz_j^2 .
\end{align*}
For the last step, \(2-\alpha_q\le q\), whence
\(\sum_j w_j y_j^2\le\sum_j U_j^q=2n\). Apply
\(z_j^2\le2(z_j-\dot s\,y_j)^2+2\dot s^2y_j^2\).

Return to the whole matrix and put
\(U_{ij}=(1+(x_{ij}/s_i)^2)^{1/2}\) on nonzero rows and
\(U_{ij}=1\) on zero rows. Apply~\eqref{eq:weighted} first to
each row of a direction \(z\) with exponent \(q\) and weights
\(U_{ij}\), then to the vector of row norms with exponent \(p\)
and weights \(T_i\). At exponent two the inequality is an equality.
Using \(\sum_j U_{ij}^q\le2n\) and \(\sum_i T_i^p\le2m\) gives
\[
 \norm z_{p,q}^2\le (2m)^{2/p-1}(2n)^{2/q-1}
 \sum_{i,j} T_i^{-(2-p)}U_{ij}^{-(2-q)} z_{ij}^2 .
\]
The prefactor is at most \(4W^2\). After adding the quadratic
term the coefficient of \(z_{ij}^2\) in the lower bound on the
second derivative is
\[
 a+\tfrac18 T_i^{-\alpha_p}U_{ij}^{-\alpha_q}
 \ge\tfrac12 a^{2/3}T_i^{-(2-p)}U_{ij}^{-(2-q)} .
\]
Thus the second derivative is at least \(a^{2/3}N(z)^2/8\).
The quadratic alone gives \(a\abs z^2\ge aN(z)^2\).

Along a segment each row is identically zero or vanishes at most
once. In the former case its direction is zero. In the latter,
if the row vanishes at \(t_0\), its contribution is
\(n\psi_p((t-t_0)S(z_i))\) by homogeneity and evenness.
Its first derivative is continuous through \(t_0\). The bounds
therefore integrate over the whole segment.
\end{proof}

\subsection{Upper bound}\label{sec:mixed-upper}

\begin{proof}[Proof of the upper bound in Theorem~\ref{thm:mixed}]
For \(1\le p,q\le2\), Lemma~\ref{lem:mixed-curvature} gives
\eqref{eq:modulus}. By H\"older's inequality within and across rows,
\[
 \abs x\le\norm x_1=\sum_{i,j}\abs{x_{ij}}
 \le m^{1-1/p}n^{1-1/q}\norm x_{p,q}\le d\qquad (x\in\B).
\]
Since \(a_{-J}\le1/d\) and \(\phi(x)\le d\), we have
\(0\le R_{-J}(x)\le3d/2\). Lemma~\ref{lem:path} now gives
\(O(d)\) total movement in \(N\), including the first move.
Lemma~\ref{lem:doubling} gives competitive ratio \(O(\sqrt{mn})\).

For arbitrary exponents put \(p_0=\min\{p,2\}\) and
\(q_0=\min\{q,2\}\). Norm comparison in each index gives
\[
 \norm z_{p,q}\le\norm z_{p_0,q_0}\le
 m^{1/p_0-1/p} n^{1/q_0-1/q}\norm z_{p,q}.
\]
Run the preceding algorithm with \(p_0,q_0\). The first
inequality bounds the online cost and the second compares the
offline optima. Multiplying the resulting factor by \(\sqrt{mn}\)
gives the stated upper bound.
\end{proof}

\subsection{Lower bound}\label{sec:mixed-lower}

\begin{proof}[Proof of the lower bound in Theorem~\ref{thm:mixed}]
Choose powers of two \(M\le m<2M\) and \(N\le n<2N\).
We work in the first \(M\times N\) block, setting all other
entries to zero. Let \(k=MN\), and let \(C\) be the cube of matrices
in this block whose entries have absolute value at most
\(\rho=M^{-1/p}N^{-1/q}\). Each row has \(\ell_q\) norm at most
\(N^{1/q}\rho\), so \(\norm{x}_{p,q}\le M^{1/p}N^{1/q}\rho=1\)
for every \(x\in C\).

We first relate movement to the volume of a linear image of \(C\).
Let \(A\) be an invertible \(k\times k\) matrix with rows
\(a_1,\ldots,a_k\) of dual norm at most one, identifying each
block with a vector in row order. For \(y\in AC\), start at zero
and reveal the coordinates of \(y\) one at a time through the requests
\[
 K_j(y)=\{x\in C:a_i x=y_i\text{ for }1\le i\le j\}.
\]
These sets are closed, convex, nested and contain \(A^{-1}y\).
The offline cost is at most one. At step \(j\), feasibility and
the dual norm bound give
\[
 \norm{x_j-x_{j-1}}_{p,q}
 \ge \abs{a_j(x_j-x_{j-1})}
 =\abs{y_j-a_jx_{j-1}} .
\]
Suppose an algorithm has expected movement at most \(b\) on
each of these fixed sequences. The quantity
\(\widehat y_j(y_1,\ldots,y_{j-1})=\E[a_jx_{j-1}]\) depends only on the
earlier coordinates. Jensen's inequality and summation show that
every \(y\in AC\) satisfies
\begin{equation}\label{eq:mixed-cost}
 \sum_{j=1}^k\abs{y_j-\widehat y_j(y_1,\ldots,y_{j-1})}\le b .
\end{equation}

Any compact set of vectors satisfying~\eqref{eq:mixed-cost} has
volume at most \((2b)^k/k!\). To see this, argue by induction on
\(k\). For \(k=1\) the set lies in \([\widehat y_1-b,\widehat y_1+b]\).
For \(k>1\), fix \(y_1=s\). The section is empty if
\(\abs{s-\widehat y_1}>b\). Otherwise the remaining \(k-1\) coordinates
satisfy the same inequality with budget \(b-\abs{s-\widehat y_1}\).
Applying the induction hypothesis to each section of \(AC\)
and integrating gives
\[
 (2\rho)^k\abs{\det A}
 =\operatorname{vol}_k(AC)
 \le \int_{\widehat y_1-b}^{\widehat y_1+b}
 \frac{[2(b-\abs{s-\widehat y_1})]^{k-1}}{(k-1)!}\dif s
 =\frac{(2b)^k}{k!}.
\]
Taking \(k\)th roots and using
\(\log(k!)\ge\int_1^k\log t\dif t\ge k\log k-k\), we obtain
\(b\ge (k/e)\rho\abs{\det A}^{1/k}\).

We choose the two factors of \(A\) using the Hadamard construction
of Bubeck et al.~\cite[Lemma~5.4]{BKL} for exponents at most two
and the coordinate construction of Friedman and Linial~\cite{FL}
for larger exponents.
For a power of two \(l\), let \(H_l\) be a Hadamard matrix, obtained
from \(H_1=(1)\) by taking repeated Kronecker products with
\(\left(\begin{smallmatrix}1&1\\1&-1\end{smallmatrix}\right)\).
For \(1\le s\le\infty\) with conjugate exponent \(s'\), put
\[
 A_{l,s}=
 \begin{cases}
 l^{-1/s'}H_l,&s\le2,\\
 \Id_l,&s>2.
 \end{cases}
\]
Every row has \(\ell_{s'}\) norm one. Since
\(H_lH_l^\top=l\Id_l\), we have \(\abs{\det H_l}=l^{l/2}\)
and hence \(\abs{\det A_{l,s}}^{1/l}=l^{(1/s-1/2)_+}\),
where \(t_+=\max\{t,0\}\).

Take \(A=A_{M,p}\otimes A_{N,q}\). Each row has entries \(u_i v_j\)
with \(\norm u_{p'}=\norm v_{q'}=1\). H\"older's inequality within
and across rows gives
\[
 \left|\sum_{i,j}u_i v_j x_{ij}\right|
 \le\sum_i\abs{u_i}\norm{x_i}_q\le\norm x_{p,q}.
\]
Thus the rows have dual norm at most one. The determinant formula
for a Kronecker product gives
\begin{align*}
 b &\ge \frac{MN}{e}\,M^{-1/p}N^{-1/q}
        \abs{\det A_{M,p}}^{1/M}\abs{\det A_{N,q}}^{1/N}\\
   &=\frac1e M^{1-1/p+(1/p-1/2)_+}N^{1-1/q+(1/q-1/2)_+}
     =\frac1e M^{\beta(p)}N^{\beta(q)} .
\end{align*}
Since \(M>m/2\), \(N>n/2\) and both exponents are at most one,
this is at least \(m^{\beta(p)}n^{\beta(q)}/(4e)\).
Every \(y\in AC\) fixes the whole request sequence independently
of the algorithm's random choices. The bound therefore holds for
randomized algorithms on fixed sequences.
\end{proof}

\clearpage
\section{The Euclidean Centers as Reflected Proximal Maps}\label{sec:moreau}

In the Euclidean case the midpoint in~\eqref{eq:midpoint} has a
variational interpretation. Before adding the perturbation, the
midpoint of \(w\) and its candidate center is a proximal point.
We derive this representation for a fixed request \(K\).

Recall that for a finite convex function \(f\) on \(\R^d\) and \(\tau>0\) the Moreau
envelope and proximal map are given by~\cite[Sections~2.3 and~3.1]{PB}
\[
 e_\tau f(w)=\min_v\left\{f(v)+\frac{\abs{w-v}^2}{2\tau}\right\},
 \qquad
 \operatorname{prox}_{\tau f}(w)
 =\underset{v}{\arg\min}\left\{f(v)+\frac{\abs{w-v}^2}{2\tau}\right\}.
\]
Set
\[
 V_J^K(w)=\frac{a_J}{2}\E\operatorname{dist}(w+\sigma_J Z,K)^2,
 \qquad
 f_i^K(v)=\E V_{i+1}^K(v+\tfrac{\sigma_i}{2}Z)\quad(i<J),
\]
and, in decreasing order of \(i\), define
\begin{equation}\label{eq:moreau}
 V_i^K(w)=\min_{v\in\R^d}\{a_i\abs{w-v}^2+f_i^K(v)\},
 \qquad v_i^K(w)=\operatorname{prox}_{f_i^K/(2a_i)}(w).
\end{equation}
The squared distance to \(K\) is convex. Averaging and taking a
Moreau envelope preserve convexity, so each \(V_i^K\) is convex.
All these functions are finite and grow at most quadratically,
as seen by taking \(v=w\) in~\eqref{eq:moreau}.

To relate this recursion to~\eqref{eq:potential}, set
\[
 b_J=d\lambda_J^2/a_J,\qquad
 b_i=b_{i+1}+d\lambda_i^2/(2a_i)\quad(i<J).
\]
We claim that
\begin{equation}\label{eq:equivalent}
 V_i^K(w)=\frac{a_i}{2}\abs w^2-F_i^K(a_i w)+b_i,\qquad
 C_i^K(w)=2v_i^K(w)-w\quad(i<J),
\end{equation}
where the first equality holds at level \(J\) as well.
For \(i=J\), completing the square in~\eqref{eq:terminal-value}
gives the first equality since \(\phi=0\) and \(\E\abs Z^2=2d\).

For the induction step put \(a=a_i\) and \(v=(w+u)/2\).
Then \(a w+a u+\lambda_i Z=a_{i+1}(v+\sigma_i Z/2)\).
Substituting the identity for \(V_{i+1}^K\) into~\eqref{eq:potential}
and using \(u=2v-w\) yields
\[
\begin{aligned}
 F_i^K(a w)
 &=b_{i+1}+\frac{d\lambda_i^2}{2a}
   +\max_v\left\{a\abs v^2-\tfrac a2\abs{2v-w}^2-f_i^K(v)\right\}\\
 &=b_i+\tfrac a2\abs w^2-\min_v\{a\abs{w-v}^2+f_i^K(v)\}.
\end{aligned}
\]
The maximizing \(u\) is \(C_i^K(w)\) by Lemma~\ref{lem:gradient}.
Thus \(v_i^K(w)=(w+C_i^K(w))/2\), proving~\eqref{eq:equivalent}.

In particular, \(C_i^K\) is a reflected proximal map for \(i<J\). For
\(v=v_i^K(w)\) and \(v'=v_i^K(w')\), firm nonexpansiveness of
the proximal map~\cite[Section~2.3]{PB} gives
\(\abs{v-v'}^2\le\ip{v-v'}{w-w'}\). Expanding
\(\abs{2(v-v')-(w-w')}^2\) recovers~\eqref{eq:center-lipschitz}.

\clearpage
\section{A polynomial-time implementation}\label{sec:poly}

We implement Algorithm~\ref{alg:main} for polyhedral requests.
Direct sampling of nested expectations can multiply the work at
successive levels, so we use multilevel sampling. A small error
in a center can change a restart decision. We therefore randomize
the test in a range where either decision is inexpensive.

\begin{theorem}[Computation]\label{thm:poly}
Suppose the initial point is rational, each request is given by
rational linear inequalities, and \(p\) is rational in
\([1,\infty)\) or \(p=\infty\). There is a randomized online
algorithm that returns a rational point in \(K_t\) on every
round \(t\). Its running time on round \(t\) is polynomial in
\(d\), \(t\), and the binary encoding length of \(p\), the initial
point and the input prefix. For every finite \(T\),
\[
 \E\ALG_p(T)\lesssim
 \max\{\sqrt d,d^{1-1/p}\}\,\E\OPT_p(T).
\]
The requests may depend on past outputs. No horizon is required.
\end{theorem}

Translate the initial point to zero. First consider
\(1\le p\le2\) and a phase of nested polytopes in
\(\B=d^{1/p}B_p^d\). We keep \(N(z)=d^{1/2-1/p}\norm z_p\),
\(a_i=2^i\), \(\lambda_i=2^{i/12}\) and the levels \(I,\ldots,J\)
as above. Here \(I=0\) for \(p=2\), \(I=-J\) otherwise, and
\(2^J\) is the least power of two at least \(d^6\). Section~\ref{sec:finite} gives the normalization
and the finite-precision implementation.

\subsection{Estimating a center}\label{sec:ml}

Fix one request \(K\). Use the scaled input \(\theta=a_i w\)
from~\eqref{eq:general-output} and estimate the corresponding shift
\(s_i(\theta)=a_i C_i^K(\theta/a_i)\). Put \(P=a_J P_K\) and
\(A=a_J d\). By~\eqref{eq:center-lipschitz} and the bound for \(P_K\)
in Section~\ref{sec:value}, both \(s_i\) and \(P\) are \(1\)-Lipschitz
in Euclidean norm. Their values have Euclidean norm at most \(A\),
since \(\abs x\le\norm x_1\le d\) on \(\B\). Multiplying
\eqref{eq:center-terminal} and~\eqref{eq:center-fixed-point} by
the corresponding \(a_i\) gives
\begin{equation}\label{eq:scaled-shift}
 s_J(\theta)=\E P(\theta+\lambda_J Z),\qquad
 s_i(\theta)=\tfrac12\E s_{i+1}(\theta+s_i(\theta)+\lambda_i Z)
 \quad(i<J).
\end{equation}

We combine multilevel sampling~\cite{Gil} with recursive estimators
for nested expectations~\cite{BJK} and fixed points~\cite{BJKK}. At order \(k\), first
estimate the shift in the argument of~\eqref{eq:scaled-shift} at
order \(k-1\). Then expand the next level's estimate as a sum
of successive differences. The inexpensive differences at low
orders receive the most samples. The order decreases in every
recursive call, including calls that stay at the same level.

Let \(\xi_i\) be a dyadic vector coupled to \(\lambda_i Z\) with
root mean square Euclidean error at most \(\varepsilon\).
Let \(\widehat P\) be dyadic with pointwise Euclidean error
at most \(\varepsilon\) from \(P\). All draws and recursive
calls use fresh randomness. The two terms of a difference in
line 7 use the same input \(X\).

\begin{center}
\small
\leavevmode\refstepcounter{algorithm}\label{alg:ml}
\setlength{\tabcolsep}{.45em}
\renewcommand{\arraystretch}{1.14}
\begin{tabular*}{\linewidth}{@{}r@{\hspace{1em}}l@{\extracolsep{\fill}}l@{}}
\toprule
\multicolumn{3}{@{}l}{\textbf{Algorithm \thealgorithm.}
\(\textsc{Shift}(i,k,\theta)\) for the fixed request \(K\)}\\
\midrule
1 & \textbf{if} \(k=0\) \textbf{then return} \(0\)\\
2 & \textbf{if} \(i=J\) \textbf{then return} the mean of \(4^k\) independent draws of
\(\widehat P(\theta+\xi_J)\)\\
3 & \(y\gets\textsc{Shift}(i,k-1,\theta)\), \quad \(s\gets0\)\\
4 & \textbf{for} \(\ell=1,\ldots,k-1\) \textbf{do}\\
5 & \quad \textbf{repeat} \(4^{k-\ell}\) times\\
6 & \qquad \(X\gets\theta+y+\xi_i\) with a fresh draw of \(\xi_i\)\\
7 & \qquad \(s\gets s+
 \big(\textsc{Shift}(i+1,\ell,X)-\textsc{Shift}(i+1,\ell-1,X)\big)/(2\cdot4^{k-\ell})\)\\
8 & \textbf{return} \(s\)\\
\bottomrule
\end{tabular*}
\end{center}

\begin{lemma}\label{lem:ml}
For \(0<\eta<1\), Algorithm~\ref{alg:ml} can estimate
\(s_i(\theta)\) with root mean square Euclidean error at most
\(\eta\), uniformly over dyadic inputs \(\theta\), using
\(\operatorname{poly}(d,1/\eta)\) arithmetic operations, draws
and evaluations of \(\widehat P\).
\end{lemma}
\begin{proof}
Let \(r=2/3\). Take the least \(k_*\) with
\(A\,24^{J-I}r^{k_*}\le\eta\) and put \(\varepsilon=2^{-k_*-3}\).
Since \(J-I=O(\log(2d))\) and \(A=O(d^7)\), we have
\(k_*=O(1+\log(d/\eta))\). Write \(e_{i,k}\) for the supremum
over inputs of the root mean square error at level \(i\) and
order \(k\). We claim that
\[
 e_{i,k}\le A\,24^{J-i}r^k,\qquad 0\le k\le k_* .
\]
At order zero use \(\abs{s_i(\theta)}\le A\). At level \(J\)
and positive order, averaging \(4^k\) independent exact samples
gives error at most \(A2^{-k}\). The perturbation coupling and
the approximation of \(P\) add at most \(2\varepsilon\) by
nonexpansiveness. Thus \(e_{J,k}\le Ar^k\), since
\(2^{-k}\le3r^k/4\) and \(2\varepsilon\le r^k/4\).

For \(i<J\), condition on \(y\) in line 3. The conditional mean
telescopes to one half of the expected order-\((k-1)\) estimate
at level \(i+1\) evaluated at \(\theta+y+\xi_i\). This holds
even for \(k=1\), when the sum is empty. By~\eqref{eq:scaled-shift}
and nonexpansiveness, the root mean square error of this conditional
mean is at most \((e_{i+1,k-1}+e_{i,k-1}+\varepsilon)/2\).
The three terms account for estimating the next shift, using \(y\)
for the current shift and approximating the perturbation.

Both terms in a sampled difference approximate \(s_{i+1}(X)\).
Its root mean square norm is at most \(e_{i+1,\ell}+e_{i+1,\ell-1}\).
Averaging \(4^{k-\ell}\) conditionally independent copies reduces
the standard deviation by a factor of \(2^{k-\ell}\). Adding
the bounds by the triangle inequality gives
\[
 e_{i,k}\le
 \tfrac12(e_{i+1,k-1}+e_{i,k-1}+\varepsilon)
 +\tfrac12\sum_{\ell=1}^{k-1}2^{\ell-k}
       (e_{i+1,\ell}+e_{i+1,\ell-1}).
\]
Insert the induction bounds and divide by \(A\,24^{J-i}r^k\).
Using \(\sum_{h\ge1}(2r)^{-h}=1/(2r-1)\), the ratio is at most
\[
 \frac1{2r}+\frac1{48}\left(\frac1r+
                 \frac{1+1/r}{2r-1}\right)+\frac1{384}
 =\frac{15}{16}+\frac1{384}<1 .
\]
Here \(i<J\) and \(\varepsilon\le r^k/8\) give the last term.

Counting terminal draws as separate nodes, the order-\(k\)
recursion has at most \(9^k\) nodes. At order zero there is one
node. At level \(J\) and positive order there are
\(1+4^k\le9^k\). At any earlier level, induction gives at most
\[
 1+9^{k-1}+\sum_{\ell=1}^{k-1}4^{k-\ell}(9^\ell+9^{\ell-1})
 =1+9^k-2\cdot4^k\le9^k .
\]
At order \(k_*\) this is polynomial in \(d\) and \(1/\eta\).
\end{proof}

\subsection{Sampling the online decision}\label{sec:simulate}

At level \(i\) let \(c_i\) be the stored center and \(y\) the
candidate. Put \(z=a_i(c_i-y)\). By homogeneity, the distance
test in line 5 of Algorithm~\ref{alg:main}, with the update rule
from Section~\ref{sec:basic}, is \(\abs z^2>N(z)\).
We replace this test by a restart with probability
\begin{equation}\label{eq:probability}
 \pi(z)=\min\{1,d\,(\abs z^2-N(z))_+\}.
\end{equation}
For the moment use exact centers. Fix a table of numbers
\(U_{ij}\in[0,1)\), one for each level \(i<J\) and original
round \(j\) of the phase. When level \(i\) has a stored center
and no earlier level has restarted on round \(j\), replace the
distance test in line 5 by \(U_{ij}<\pi(z)\). The flag still
forces initialization in line 6 on the first request and after
a restart at any earlier level.
Use the same table for every prefix, indexing each request by its
original round in the phase.

Every fixed table preserves the movement bound up to a constant.
Indeed, a restart triggered by the test still requires \(\abs z^2>N(z)\). If the
shift is kept, then \(\abs z^2\le N(z)+1/d\).
When \(N(z)\ge1/d\) this is at most \(2N(z)\).
When \(N(z)<1/d\), norm comparison gives
\(\abs z^2\le dN(z)^2\le N(z)\). Thus keeping the shift always
implies
\[
 a_i\abs{c_i-y}^2\le2N(c_i-y).
\]
Thus the quadratic cost on a retained shift is at most twice
the minimum in~\eqref{eq:transfer}. The restart estimate is
unchanged. For a fixed table, blocks at level \(i\) still depend
only on perturbations before \(i\), and a restart still forces all
later levels to use their candidates. Thus the conditional mean difference
in the proof of Lemma~\ref{lem:adjacent} still vanishes at each
parent block start. Equation~\eqref{eq:forward} holds with
\(2\varepsilon_i\) in place of \(\varepsilon_i\), so the product in
the proof of Lemma~\ref{lem:path} remains bounded.

Now average the exact outputs over independent uniform table
entries. The resulting reference path \(x_t^{\rm ref}\) is a
deterministic function of the requests, with \(O(d)\) movement
in \(N\) in a normalized phase by convexity and Lemma~\ref{lem:path}.

To sample this average on round \(t\), draw a fresh table and
independent \(Z^{(I)},\ldots,Z^{(J)}\). For this sample we need
the centers that these draws would have produced on the requests
seen so far. We recover them one level at a time. At level \(I\)
start at the first round \(b\) of the phase. At each later level
start at the beginning \(v\) of the current block of its parent.
Line 6 of Algorithm~\ref{alg:main} initializes the level on \(K_v\).
The input stays fixed through \(t\) because the parent keeps its
center throughout this block. Hence scanning \(K_v,\ldots,K_t\)
with the sampled table recovers exactly the stored center and
the beginning of its current block. These determine the input
and starting round for the next level. Inducting over the levels
recovers the same terminal maximizer
\(P_{K_t}(\theta_J+\lambda_J Z^{(J)})\) as in~\eqref{eq:general-output}.
This description uses exact centers.
Algorithm~\ref{alg:sample} below approximates the same computation.

The function \(\pi\) is \(5d\)-Lipschitz in Euclidean norm.
On the ball of radius two, the squared length is \(4\)-Lipschitz
and \(N\) is \(1\)-Lipschitz. Outside this ball \(\pi=1\), since
\(N(z)\le\abs z\). A segment crossing the boundary gives the same
bound globally. This lets us control a decision error directly
by the error in the two shifts.

On global round \(t\), let \(b\) be the first round of the current
phase and set
\[
 D=2^{J-I},\qquad M=t(J-I+1),\qquad
 \eta=\frac1{256d^2 D M^2 t^2}.
\]
Use Algorithm~\ref{alg:ml} at accuracy \(\eta\) for every shift.
In the following pseudocode, \(\widehat s_i^j\) denotes such an
estimate for \(K_j\), \(\widehat\pi\in[0,1]\) is a dyadic
approximation to \(\pi\) within \(\eta\), and \(\zeta_i\) is a
dyadic approximation to \(\lambda_i Z\) with root mean square
error at most \(\eta\). All draws are fresh.

\begin{center}
\small
\leavevmode\refstepcounter{algorithm}\label{alg:sample}
\setlength{\tabcolsep}{.45em}
\renewcommand{\arraystretch}{1.14}
\begin{tabular*}{\linewidth}{@{}r@{\hspace{1em}}l@{\extracolsep{\fill}}l@{}}
\toprule
\multicolumn{3}{@{}l}{\textbf{Algorithm \thealgorithm.} One sample for normalized requests \(K_b,\ldots,K_t\)}\\
\midrule
1 & \(\theta\gets 0\), \quad \(v\gets b\)\\
2 & \textbf{for} \(i=I,\ldots,J-1\) \textbf{do}\\
3 & \quad \(u\gets\widehat s_i^v(\theta)\)\\
4 & \quad \textbf{for} \(j=v+1,\ldots,t\) \textbf{do}\\
5 & \qquad \(w\gets\widehat s_i^j(\theta)\)\\
6 & \qquad \textbf{with probability} \(\widehat\pi(u-w)\) \textbf{do} \((v,u)\gets(j,w)\)\\
7 & \quad \(\theta\gets\theta+u+\zeta_i\)\\
8 & \textbf{return} a rational point in \(K_t\) within \(\eta/a_J\) of \(P_{K_t}(\theta+\zeta_J)\)\\
\bottomrule
\end{tabular*}
\end{center}

\begin{lemma}\label{lem:sample}
Conditional on the history through the arrival of \(K_t\), the
average \(\widehat x_t\) of \(4d^2t^4\) independent samples from
Algorithm~\ref{alg:sample} belongs to \(K_t\) and satisfies
\(\E N(\widehat x_t-x_t^{\rm ref})\le t^{-2}\).
\end{lemma}
\begin{proof}
Couple one implemented sample \(\widehat Y\) to an exact sample
\(Y\) of the reference average. Use coupled perturbations and
the same uniform number \(U_{ij}\) to compare the two restart
probabilities at each test. In the exact sample the shifts,
perturbations and terminal maximizer are exact. Averaging the maximizer
in line 9 of Algorithm~\ref{alg:main} over the perturbations and
the table gives \(\E Y=x_t^{\rm ref}\).

Let \(\mathcal E\) be the sum of all shift estimation errors, measured at
the inputs actually used by the implementation, all perturbation
errors, and the terminal optimization error multiplied by \(a_J\).
Use Euclidean length for each error. There are at most \(M\)
shift estimates, at most \(M\) perturbations and one terminal
optimization. Each error has conditional mean at most \(\eta\)
given the input of its call. Thus \(\E\mathcal E\le3M\eta\).

Until the first disagreement, the two runs enter each level with
the same suffix. If their inputs at level \(i\) differ by \(e_i\),
the corresponding shifts differ by at most \(e_i\) plus their
estimation errors, by nonexpansiveness of \(s_i\). Hence
\(e_I=0\) and, after a level with matching decisions,
\[
 e_{i+1}\le 2e_i+\mathcal E,\qquad e_i\le(2^{i-I}-1)\mathcal E .
\]
In particular each shift differs by at most \(D\mathcal E\), including
the stored shift since it was selected on the same round in
both runs. Just before each test, the conditional probability
of a first disagreement is the absolute difference of the two
probabilities if there has been no earlier disagreement, and
zero otherwise. This difference is bounded by \(10dD\mathcal E+\eta\)
by Lipschitz continuity of \(\pi\). Taking expectations and
summing over at most \(M\) tests gives
\[
 \Pr(\text{some disagreement})\le M(10dD\,\E\mathcal E+\eta).
\]
Here the fresh uniform number is independent of the two probabilities
at its test. We use \(\mathcal E\) only to bound their difference
pointwise, without conditioning on future errors.

When all decisions agree, nonexpansiveness of \(P=a_JP_{K_t}\)
gives \(\abs{\widehat Y-Y}\le D\mathcal E/a_J\). Otherwise feasibility
bounds this distance by \(2d\). Consequently
\[
 \abs{\E\widehat Y-x_t^{\rm ref}}
 \le D\,\E\mathcal E+2dM(10dD\,\E\mathcal E+\eta)
 \le65d^2DM^2\eta\le\frac1{2t^2}.
\]
An average of \(L\) independent samples has expected Euclidean
distance at most \(d/\sqrt L\) from its mean, since every
sample has length at most \(d\). Taking \(L=4d^2t^4\) and using
\(N\le\abs{\cdot}\) proves the estimate. Convexity of \(K_t\)
gives feasibility.
\end{proof}

\subsection{Rational requests and finite precision}\label{sec:finite}

\paragraph{Normalization.}
The ball used in Lemma~\ref{lem:doubling} need not be polyhedral.
For \(1\le p\le2\), let \(l=\lceil\log_2 d\rceil\) and put
\[
 b(y)=\max\big\{0,\ \max_{0\le k\le l}
        2^{\lfloor k(p-1)\rfloor}(\abs y-2^k)\big\},
 \qquad Q=\{x:\textstyle\sum_j b(x_j)\le d\},
\]
where \(k\) is integral. A rational extended formulation uses one
nonnegative auxiliary variable per coordinate, constrained to
dominate the \(2(l+1)\) affine terms for that coordinate. The
sum of the variables is at most \(d\).

We have \(\B\subseteq Q\subseteq20\B\). Each positive term
defining \(b(y)\) is at most \(\abs y^{p-1}\abs y\), proving the
first inclusion. For \(x\in Q\), the term \(k=0\) gives
\(\abs{x_j}\le d+1\). For \(y=x_j\) with \(\abs y\ge2\), choose
\(k=\lfloor\log_2\abs y\rfloor-1\). Then
\(\abs y/4<2^k\le\abs y/2\), so
\[
 b(y)\ge\tfrac12(\abs y/4)^{p-1}\abs y/2\ge\abs y^p/16 .
\]
The remaining coordinates contribute at most \(4d\) to
\(\norm x_p^p\). Thus \(\norm x_p^p\le20d\), proving the claim.

Let \(\rho_t\) be the least \(\rho\ge0\) with
\(K_t\cap(\rho Q/20)\ne\varnothing\). This is a rational linear
program. For an extended formulation \(A x+Bz\le c\) of \(Q\),
impose \(20Ax+Bz'\le\rho c\) with scaled auxiliary variables
\(z'\). Boundedness forces \(x=0\) when \(\rho=0\). The inclusions
give
\[
 \OPT_p(t)/d^{1/p}\le\rho_t\le20\OPT_p(t)/d^{1/p}.
\]
At \(\rho_t=0\) stay at zero. Otherwise round \(\rho_t\) up to a
power of two \(R_t\). During each phase of constant \(R_t\) use
the normalized requests \((K_t/R_t)\cap(Q/20)\). They are nested
nonempty rational polytopes in \(\B\), including when the original
sets are unbounded or lower-dimensional. Rational linear programming
gives \(\rho_t\) and \(R_t\) with polynomial encoding length, and
\(R_t d^{1/p}\le40\OPT_p(t)\).

\paragraph{Perturbations and restart probabilities.}
To sample a Laplace variable use a uniform sign times \(-\log U\),
where \(U\) is uniform on \((0,1)\). For a power of two \(m\),
replace \(U\) by the midpoint \(\widehat U\) of its cell among \(m\)
equal intervals. On the first cell substitute \(v=mU\). On
cell \(j\ge1\), counting from zero, the derivative of \(\log U\)
is at most \(m/j\). Thus
\[
 \E\abs{\log U-\log\widehat U}^2
 \le m^{-1}\left(\int_0^1\log^2(2v)\dif v
             +\sum_{j\ge1}\frac1{4j^2}\right)=O(m^{-1}).
\]
Since \(\lambda_J=O(\sqrt d)\), the mean squared error of a
scaled vector is \(O(d^2/m)\) before arithmetic rounding.
For error tolerance \(\tau\in\{\varepsilon,\eta\}\), choose the
least power of two \(m\ge C d^2/\tau^2\) with \(C\) sufficiently
large, and round each scaled entry to error at most
\(\tau/(2\sqrt d)\). This gives the required coupling with
\(O(\log(d/\tau))\) bits per coordinate.

For a dyadic difference \(z\), return probability one if
\(\abs z^2\ge4\). Otherwise evaluating \(N(z)\) to absolute
error \(\eta/(2d)\) suffices in~\eqref{eq:probability}.
Round the clipped result to a dyadic probability with additional
error at most \(\eta/2\). Sampling this probability uses only
the corresponding number of binary digits of a uniform variable.

\paragraph{Feasible terminal points.}
The penalty in~\eqref{eq:reg} satisfies \(0\le\psi_p''(u)\le2\) by the formula
in~\eqref{eq:scalar}, since \(1+(p-1)u^2\le1+u^2\).
Thus \(0\preceq\nabla^2\phi\preceq2\Id\), also for \(\phi=0\).
For any input \(w\), the maximizer \(P_K(w)\) is a fixed point of
\begin{equation}\label{eq:project}
 T_w(x)=\Pi_K\left(\frac{w+2x-\nabla\phi(x)}{a_J+2}\right).
\end{equation}
Indeed, the projection condition at a fixed point is
\(\ip{w-\nabla\phi(x)-a_Jx}{y-x}\le0\) for all \(y\in K\),
exactly the first-order optimality condition. The map
\(x\mapsto2x-\nabla\phi(x)\) is \(2\)-Lipschitz by the Hessian
bound. Hence \(T_w\) has contraction factor at most
\(2/(a_J+2)\le2/3\), including when \(d=1\).

Start at zero, round the input of each projection to Euclidean
error at most \(\tau/(12a_J)\), and compute the projection
exactly by rational convex quadratic programming~\cite{KTK}.
The auxiliary variables may be left unpenalized. By nonexpansiveness
of projection, the error after \(k\) steps is at most
\((2/3)^k d+\tau/(4a_J)\). Taking \(O(\log(A/\tau))\) steps
gives a feasible rational point within \(\tau/(2a_J)\) of
\(P_K(w)\). For Algorithm~\ref{alg:ml}, take \(\tau=\varepsilon\),
multiply by \(a_J\), and round to error at most \(\varepsilon/2\)
to obtain \(\widehat P\). In Algorithm~\ref{alg:sample}, use
\(\tau=\eta\) and keep the last projection without further rounding.

\paragraph{Bit complexity.}
To evaluate the perturbation scales, use \(\lambda_i=a_i^{1/12}\).
For the norm computation, handle \(z=0\) separately and otherwise
divide the coordinates by \(\norm z_\infty\) before taking powers.
The sum of the resulting \(p\)-th powers of absolute values lies
in \([1,d]\), so its \(1/p\)-th power is well conditioned.
For the gradient, \(\psi_p'(u)=p u(1+u^2)^{p/2-1}\) and
\(\abs u\le d\). For each positive rational base, extract its
power of two to reduce the logarithm to \([1,2]\).
On this interval use the series for
\(2\operatorname{arctanh}((x-1)/(x+1))\), whose argument has
magnitude at most \(1/3\). For powers use
\(\exp(\alpha\log x)\) with range reduction and the exponential
series. Zero bases with positive exponents are handled exactly.
All exponents used for these evaluations are bounded. These
operations take polynomial time in the input bit length and the
requested number of bits.

Use a common dyadic grid with \(B=O(\log(d/\varepsilon)+\log(1/\eta))\)
fractional bits for \(\widehat P\) and the perturbations.
The remaining additions and averages in Algorithm~\ref{alg:ml}
are exact. An order-\(k\) result needs at most \(B+3k\)
fractional bits by induction, since line 7 adds
\(2(k-\ell)+1\) bits to an order-\(\ell\) estimate.
Its length is at most \(A2^k\). At the last level use
\(A+\varepsilon\le2A\), and at earlier levels use
\(\frac12\sum_{\ell=1}^{k-1}A(2^\ell+2^{\ell-1})\le A2^k\).
Each input adds at most \(O(J-I+k_*+1)\) such shifts and bounded
perturbations along a branch. Rounding each projection input
anew keeps the bit lengths of the quadratic programs polynomial.
The denominator of a final average needs at most the sum of the
denominator bit lengths of the rational points plus the bit length
of the sample count.

\begin{proof}[Proof of Theorem~\ref{thm:poly}]
For \(p\le2\), play \(R_t\widehat x_t\) in each positive phase
and zero before the first such phase. This point is rational and
feasible by construction. Since \(D=2^{J-I}\le 2^{2J}=O(d^{12})\),
the inverse accuracy \(1/\eta\) is polynomial in \(d,t\).
Lemma~\ref{lem:ml} and the preceding bit bounds therefore give
the asserted running time.

For every realized sequence, the rescaled reference path costs
\(O(\sqrt d)\OPT_p(T)\) in \(\ell_p\). Indeed each phase costs
\(O(R_t d)\) in \(N\), or \(O(R_t d^{1/p}\sqrt d)\) in \(\ell_p\).
The transition between phases costs at most the sum of the two
radii, and the distinct radii \(R_t d^{1/p}\) grow geometrically
to at most \(40\OPT_p(T)\). By the triangle inequality, each
deviation from the reference path is charged at most twice.
Put \(R_t=0\) before the first positive phase.
Lemma~\ref{lem:sample} bounds the expected additional cost by
\[
 2d^{1/p-1/2}\sum_{t=1}^T\frac{\E R_t}{t^2}
 \le \frac{80}{\sqrt d}\,\E\OPT_p(T)\sum_{t\ge1}t^{-2}.
\]
Conditioning on the prefix before drawing the current samples
allows future requests to depend on past outputs. For \(p>2\),
run the implementation at \(p=2\). The two norm comparisons
in Section~\ref{sec:smallp} hold on each realized
sequence, giving the factor \(d^{1-1/p}\) in expectation.
\end{proof}

Increasing the sample size gives a guarantee on all prefixes at once. For rational \(0<\delta<1\), take
\(L=8d^3t^4\lceil\log_2(4dt^2/\delta)\rceil\) samples on round
\(t\). Each normalized coordinate lies in \([-d,d]\).
Conditionally on the current prefix, Hoeffding's
inequality~\cite{Hoe} bounds the probability that any coordinate
of the average differs from its mean by more than
\(1/(2\sqrt d\,t^2)\) by
\[
 2d\exp(-L/(8d^3t^4))\le\delta/(2t^2).
\]
Otherwise its Euclidean deviation is at most \(1/(2t^2)\).
Adding the bias bound from Lemma~\ref{lem:sample} and summing
the failure probabilities gives \(N(\widehat x_t-x_t^{\rm ref})
\le t^{-2}\) on every normalized round with probability at
least \(1-\delta\). The same pathwise cost comparison now
applies to every prefix on this event.
\end{document}